\documentclass[fleqn,usenatbib]{rasti}

\usepackage{newtxtext,newtxmath}

\usepackage[T1]{fontenc}

\DeclareRobustCommand{\VAN}[3]{#2}
\let\VANthebibliography\thebibliography
\def\thebibliography{\DeclareRobustCommand{\VAN}[3]{##3}\VANthebibliography}

\usepackage{graphicx}	
\usepackage{amsmath}	
\usepackage{booktabs}   

\usepackage{xcolor}
\usepackage{listings}
\usepackage{xspace}

\newcommand{\gaia}{\textit{Gaia}\xspace}
\newcommand{\gdr}[1]{\gaia~DR#1\xspace}

\usepackage{hyperref}
\usepackage{nameref}

\title[GaiaXPy]{GaiaXPy: a Python package for \gaia XP spectra}

\author[D. Ruz-Mieres]{
D. Ruz-Mieres$^{1}$\thanks{E-mail: dr540@ast.cam.ac.uk},
F. De Angeli$^{1}$,
R. Andrae$^{2,3}$,
P. Montegriffo$^{4}$,
M. Bellazzini$^{4}$,
L. Palaversa$^{5}$,
D. W. Evans$^{1}$
\\
$^{1}$Institute of Astronomy, University of Cambridge, Madingley Road, Cambridge CB3 0HA, UK\\
$^{2}$Max Planck Institute for Astronomy, K\"{o}nigstuhl 17, 69117 Heidelberg, Germany\\
$^{3}$Deutsches Zentrum f\"ur Astrophysik, Postplatz 1, 02826 G\"orlitz, Germany\\
$^{4}$INAF -- Osservatorio di Astrofisica e Scienza dello Spazio di Bologna, via Gobetti 93/3, 40129 Bologna, Italy\\
$^{5}$Ruđer Bo\v{s}kovi\'c Institute, Bijeni\v{c}ka cesta 54, Zagreb, Croatia
}

\date{Accepted XXX. Received YYY; in original form ZZZ}

\pubyear{\the\year{}}

\begin{document}
\label{firstpage}
\pagerange{\pageref{firstpage}--\pageref{lastpage}}
\maketitle

\begin{abstract}
The low-resolution BP/RP (XP) spectra produced by the European Space Agency's \textit{Gaia} mission provide spectroscopic information for an unprecedented number of astronomical sources. Since \gdr{3}, mean spectra have been distributed through the \gaia Archive as basis-function coefficients with their correlations. While this continuous representation preserves the information contained in the spectra, many applications require transformations such as external calibration. \gdr4 for the first time releases also individual XP observations or epoch spectra. We present GaiaXPy, the official Python package developed by the \gaia Data Processing and Analysis Consortium (DPAC) for processing \textit{Gaia} XP spectra. Publicly available since DR3 and now extended to also support DR4, GaiaXPy has not previously been described in a dedicated paper. We describe the functionality, architecture, and interfaces of GaiaXPy. The package reads data from the \gaia Archive, local files, and \texttt{pandas.DataFrame}\textsuperscript{\hyperlink{cite.pandas}{*}} objects, and can write results in multiple formats. Example workflows are presented to illustrate its use. GaiaXPy provides tools to evaluate continuous mean spectra in the internal pseudo-wavelength system, reconstruct externally calibrated spectra, generate synthetic photometry in predefined or user-defined photometric systems, and simulate XP continuous spectra from spectral energy distributions. For epoch spectra, GaiaXPy evaluates the instrument model for each observation and provides tools for propagating and fitting model spectra to the observed samples. GaiaXPy provides the reference implementation for working with \textit{Gaia} XP spectra. By providing validated tools for the principal transformations of XP data, it facilitates the scientific exploitation of current and future \textit{Gaia} data releases.
\end{abstract}

\begin{keywords}
Software -- Data Methods -- Catalogues -- Techniques: spectroscopic -- Techniques: photometric
\end{keywords}



\section{Introduction}

The European Space Agency's \textit{Gaia} mission is transforming our view of the Milky Way by providing astrometric, photometric, and spectroscopic observations for an unprecedented number of sources. In addition to its astrometric and broad-band photometric measurements, \gaia obtains low-resolution spectrophotometry with the Blue Photometer (BP) and Red Photometer (RP), collectively referred to as XP. Together, the two instruments cover a broad optical wavelength range (330--1050~nm) and provide information about the spectral energy distributions of sources observed across the sky.

For the first time, \gaia Data Release 3 (DR3) made XP mean spectra available for approximately 220 million sources. \gaia Data Release 4 (DR4) includes XP mean spectra available for more than 1.8 billion sources and approximately 121 billion partially calibrated XP epoch spectra corresponding to individual transits. Unlike spectra from many conventional spectroscopic surveys, the mean spectra are not represented as independent flux measurements on a fixed wavelength grid. Instead, the internally calibrated mean BP and RP spectra are expressed as linear combinations of basis functions, with the corresponding coefficients, uncertainties, and correlations made available via the \gaia Archive \citep{EDR3-DPACP-118,EDR3-DPACP-120, DR4-DPACP-282, DR4-DPACP-287}. This continuous representation is compact and preserves the covariance information required for subsequent analysis, but it also introduces an additional processing step between the \gaia Archive data products and many common scientific applications. For example, comparison with theoretical models or spectra obtained by other instruments generally requires externally calibrated fluxes evaluated on an absolute wavelength scale. Similarly, comparisons with imaging surveys often require synthetic fluxes or magnitudes in one or more photometric systems. These operations must account for the BP and RP instrument models and propagate the uncertainties and correlations associated with the published coefficients. Reimplementing them independently is technically demanding and may lead to differences in calibration conventions or numerical treatment.

GaiaXPy is a Python package developed by the \gaia Data Processing and Analysis Consortium (DPAC) to provide an officially supported Python implementation of these operations. GaiaXPy was initially developed to support the XP products published in \gaia Data Release 3 (\gdr3), and has since been extended to support \gdr4. This paper describes GaiaXPy version~3.0.0, the first version of the package to
support both \gdr{3} and \gdr{4}. In addition to extending the functionality available for XP mean spectra, this version introduces support for XP epoch spectra.

GaiaXPy reconstructs sampled spectra in both the internal pseudo-wavelength system and the externally calibrated wavelength and flux system, and provides utilities for visualising the resulting spectra. It also generates synthetic photometry directly from the XP continuous representation, simulates \gaia XP observations from external spectral energy distributions, and includes support functionality for uncertainty analysis and conversion between wavelength and pseudo-wavelength, and vice versa. For epoch spectra, GaiaXPy evaluates the instrument model associated with each observation and provides tools for propagating model spectra through it and fitting their parameters to the observed samples.

Most of the principal functions share a common high-level interface that accepts input data as local \gaia Archive files or \texttt{pandas.DataFrame} objects, or retrieves them from the \gaia Archive using \gaia source identifiers (source IDs) or Astronomical Data Query Language (ADQL) queries. The simulation functionality, accepts spectral energy distributions provided as local files or \texttt{pandas.DataFrame} objects.

Supporting multiple \gaia releases requires to internally accommodate release-specific configuration resources, instrument models, photometric systems, and data formats while maintaining a stable interface for users. Specifically, the separation of the numerical algorithms from their release-dependent configuration is important for allowing the software to be extended to new data releases and to increase its functionality without extensive changes to the core code.

This paper presents GaiaXPy as a scientific software package and reference implementation for operating on \gaia XP spectra. Section~\ref{sec:background} introduces the continuous representation of XP spectra, its evaluation in the internal pseudo-wavelength system, external calibration, synthetic photometry, the simulation of XP continuous mean spectra, and the properties and use of XP epoch spectra. Section~\ref{sec:design} describes the package architecture, data interfaces, and handling of release-dependent configuration. Section~\ref{sec:functionality} presents the principal functionality, including spectrum reconstruction, synthetic photometry, simulation, epoch spectra, and visualisation. Section~\ref{sec:engineering} discusses the implementation, validation, and performance of the software. Representative workflows are presented in Section~\ref{sec:workflows}, followed by our conclusions.

\section{Scientific background}
\label{sec:background}

\subsection{Continuous representation of XP mean spectra}
\label{sec:mean-representation}

Unlike conventional spectroscopic surveys, the \gaia mission does not distribute BP/RP mean spectra as sampled fluxes on a fixed wavelength grid. Instead, each mean spectrum is represented as a linear combination of basis functions whose coefficients, together with their associated uncertainties and correlations, are published in the \gaia Archive. This continuous representation provides a compact description from which sampled spectra can be reconstructed and synthetic photometry, and other scientific products can be derived \citep{EDR3-DPACP-119}.

This continuous representation forms the basis of multiple scientific operations performed by GaiaXPy. Depending on the requested functionality, the same set of coefficients can be applied to different sets of bases to obtain spectra in the internal reference system \citep{EDR3-DPACP-118, DR4-DPACP-282} or in the absolute reference system \citep{EDR3-DPACP-120, DR4-DPACP-287}.

Mathematically, a mean spectrum $f_{s}(u)$ of a source $s$ is represented as

\begin{equation}
f_{s}(u) = \sum_{n=0}^{N-1} c_{s,n}b_n(u), \label{eq:mean-spectrum}
\end{equation}

where \(u\) denotes the pseudo-wavelength, $c_{s,n}$ are the published basis-function coefficients with \(N\) basis functions, and \(b_n(u)\) are the corresponding basis functions. The BP and RP spectra are represented independently using their respective basis sets.

A key difference between \gdr3 and DR4 is the choice of basis functions. The mean spectra in \gdr3 are modelled as a linear combination of Gauss-Hermite functions (55 coefficients for BP and RP), whereas in DR4 the functions correspond to cubic B-spline functions (51 coefficients for BP and 55 coefficients for RP) \citep{DR4-DPACP-282}.

While the usage of this continuous representation is recommended to make optimal use of the available information and to ensure a full treatment of covariances \citep{2026Andrae}, there will be use cases that might benefit from a more traditional format of the spectra or from a simplified analysis based on synthetic photometry in a specific set of passbands.

GaiaXPy provides a set of tools for operating on these data as served by the \gaia Archive.

\subsubsection{DR4 coefficient correction}
\label{sec:coefficient-correction}

GaiaXPy implements the coefficient correction described in \cite{DR4-DPACP-282}, which is specific to DR4 mean spectra. GaiaXPy adds a correction vector to the published coefficients before performing the requested scientific operation. This vector is selected independently for each photometer from a set of tabulated corrections distributed with the package\footnote{The correction table distributed with GaiaXPy version 3.0.0 is available at \url{https://github.com/gaia-dpci/GaiaXPy/blob/3.0.0/src/gaiaxpy/config/input_correction/C5PPV-204_corrections.csv}}. The appropriate correction vector is determined by the value of the first coefficient of the corresponding input spectrum.

GaiaXPy applies this correction by default through the \texttt{input\_correction} argument of \texttt{convert}, \texttt{calibrate}, and \texttt{generate} (Sections~\ref{sec:convert}--\ref{sec:generate}). The correction can be disabled by setting \texttt{input\_correction=False}. Section~\ref{sec:simulate} describes the corresponding treatment of simulated coefficients.

\subsubsection{Truncation of the mean continuous representation}
\label{sec:truncation}

The optimised XP basis functions are ordered such that a given mean spectrum can generally be described by a relatively small number of the lowest-order basis functions. The coefficients associated with higher-order basis functions typically have small absolute values often consistent with zero when uncertainties are taken into account. Including these insignificant coefficients in the evaluation of the continuous spectrum therefore primarily adds noise, which can appear as wave-like structures in the sampled spectrum \citep{EDR3-DPACP-118}.

For each source \(s\) and photometer \(X\), where \(X\in\{\mathrm{BP},\mathrm{RP}\}\), the \gaia Archive provides the recommended number of relevant basis functions, \(N_{s,X,\mathrm{rel}}\). Truncation suppresses the contribution of coefficients beyond this number, so that the truncated continuous spectrum is evaluated as

\begin{equation}
    f^{\mathrm{tr}}_{s,X}(u)
    =
    \sum_{n=0}^{N_{s,X,\mathrm{rel}}-1}
    c_{s,X,n}\,b_{X,n}(u).
\end{equation}

This is the same representation as Eq.~\ref{eq:mean-spectrum} with the sum limited to the recommended number of relevant basis functions. Truncation can reduce the noise in the evaluated spectrum.

GaiaXPy exposes this option through the \texttt{truncation} argument of \texttt{convert}, \texttt{calibrate}, and \texttt{generate} (Sections~\ref{sec:convert}--\ref{sec:generate}). When enabled, it uses the numbers of relevant basis functions given by the \texttt{bp\_n\_relevant\_bases} and \texttt{rp\_n\_relevant\_bases} fields in the input data.

\subsection{Evaluation in the internal reference system}
\label{sec:internal-evaluation}

The continuous representation of an XP spectrum can be evaluated at any set of positions in the internal XP reference system, usually referred to as \emph{pseudo-wavelength} \citep{EDR3-DPACP-118, DR4-DPACP-282}. Equation~\ref{eq:mean-spectrum} is applied separately to data from the BP and RP photometers. In each case, \(c_{s,n}\) are the corresponding mean-spectrum coefficients and \(b_n\) are the basis functions defining the internal reference system.

Evaluating the basis functions on a chosen pseudo-wavelength grid
\(\{u_i\}\), we can write Eq.~\ref{eq:mean-spectrum} in matrix form as

\begin{equation}
    \boldsymbol{f}_X=\mathbf{B}_X\boldsymbol{c}_X,
\end{equation}

where the elements of the design matrix are given by

\begin{equation}
    (\mathbf{B}_X)_{ik}=b_{X,k}(u_i).
\end{equation}

The covariance of the sampled spectrum follows directly from the covariance of the published coefficients. If \(\mathbf{C}_{c,X}\) denotes the coefficient covariance matrix, then

\begin{equation}
    \mathbf{C}_{f,X} = \mathbf{B}_X \mathbf{C}_{c,X} \mathbf{B}_X^{\mathsf T}.
\end{equation}

This evaluation changes only the numerical representation of the spectrum, from basis-function coefficients to sampled values. The resulting samples remain expressed in the internal XP reference system, using pseudo-wavelength and internally calibrated flux units ($\mathrm{e^-\,s^{-1}}$).

The corresponding GaiaXPy operation is described in Section~\ref{sec:convert}.

\subsection{External calibration}
\label{sec:external-calibration}

Many scientific applications require spectra expressed as physical fluxes on an absolute wavelength scale. External calibration transforms the internally calibrated continuous representation into this physical reference system through an externally calibrated instrument model \citep{EDR3-DPACP-120, DR4-DPACP-287}.

The transformation incorporates the instrument dispersion relation, response, line-spread function (LSF), and the mappings required to express the internal basis functions in physical wavelength coordinates.

As for the evaluation in the internal system, the continuous spectrum may be evaluated on an arbitrary sampling grid. In this case, however, the sampling positions are specified in physical wavelength rather than pseudo-wavelength, and the internal basis functions are replaced by an ad hoc set of inverse basis functions computed by inverting the external instrument model. The evaluation is equivalent to Eq.~\ref{eq:mean-spectrum}.

The externally calibrated BP and RP spectra are subsequently combined onto a common wavelength grid. The BP and RP instruments were designed to cover the wavelength ranges [330, 680]~nm and [640, 1050]~nm respectively. Consequently, the externally calibrated spectrum covers the range [330, 1050]~nm. In the overlap region [640, 680]~nm, the externally calibrated BP and RP spectra are combined using wavelength-dependent weights to produce a single spectrum expressed in physical wavelength ($\mathrm{nm}$) and absolute flux units ($\mathrm{W\,nm^{-1}\,m^{-2}}$). The resulting spectrum can be directly compared with observations from other instruments and theoretical spectral models. Section~\ref{sec:calibrate} describes how \texttt{calibrate} evaluates this spectrum and propagates its errors.

\subsection{Synthetic photometry}
\label{sec:synthetic-photometry}

Synthetic photometry consists of computing photometric measurements from a spectrum by integrating it over the transmission curve of a given passband. It enables spectroscopic observations to be expressed as fluxes and magnitudes that are directly comparable with observations obtained through imaging surveys \citep{bessell}.

For \gaia XP spectra, synthetic photometry is derived from the externally calibrated continuous spectrum. Following the formalism of \citet{DR3-DPACP-93}, the synthetic mean flux in a passband with transmission function \(S(\lambda)\) is

\begin{equation}
    \left\langle f_\lambda \right\rangle =
    \frac{\int f_\lambda(\lambda)\,S(\lambda)\,\lambda\,\mathrm{d}\lambda}
         {\int S(\lambda)\,\lambda\,\mathrm{d}\lambda},
\end{equation}

for Vega-like photometric systems, while for AB systems

\begin{equation}
    \left\langle f_\nu \right\rangle =
    \frac{\int f_\lambda(\lambda)\,S(\lambda)\,\lambda\,\mathrm{d}\lambda}
         {\int S(\lambda)\,(c/\lambda)\,\mathrm{d}\lambda},
\end{equation}

where \(f_\lambda(\lambda)\) is the externally calibrated spectral flux density, \(S(\lambda)\) is the passband transmission curve, and \(c\) is the speed of light.

Since the externally calibrated XP spectrum is represented as a linear combination of basis functions, the passband integrals may be expressed as linear operations on the XP coefficient vectors. This formulation enables efficient computation of synthetic photometry from the continuous XP representation and forms the basis of the \gaia synthetic photometry algorithm \citep{DR3-DPACP-93}.

Synthetic magnitudes are then obtained from the corresponding mean flux,

\begin{equation}
    m
    =
    -2.5\log_{10}\left\langle f \right\rangle
    +
    ZP,
\end{equation}

where \(ZP\) is the zero-point associated with the selected photometric passband. For details on \gdr4 synthetic photometry from XP spectra see \citet{DR4-DPACP-286}.

The corresponding GaiaXPy operation is described in Section~\ref{sec:generate}.

\subsection{Simulation}
\label{sec:simulation}

Simulation applies the instrument model in the forward direction, in contrast to external calibration. Rather than transforming internally calibrated XP spectra into physical fluxes on an absolute wavelength scale, it predicts the internally calibrated XP spectra that \gaia would observe for a given input spectral energy distribution (SED) \citep{DR4-DPACP-287}. This enables theoretical or observed spectra to be expressed in the same internal reference system as the \gaia XP spectra, facilitating direct comparisons between models and observations.

For an input SED \(f(\lambda)\), expressed in \(\mathrm{W\,m^{-2}\,nm^{-1}}\), the corresponding spectral photon distribution is

\begin{equation}
    n_p(\lambda)
    =
    \frac{10^{-8}\lambda}{hc}
    f(\lambda),
\end{equation}

where \(h\) is Planck's constant and \(c\) is the speed of light expressed in S.I. units.

The expected internally calibrated spectrum is then obtained by applying the forward instrument model

\begin{equation}
    n_e(u) = \int I(u,\lambda) n_p(\lambda) \,\mathrm{d}\lambda,
\end{equation}

where \(u\) denotes the pseudo-wavelength coordinate and \(I(u,\lambda)\) is the instrument kernel \citep{DR4-DPACP-287}. The kernel incorporates the telescope pupil area, the instrument response, the dispersion relation, the wavelength-dependent line-spread function, and the a posteriori correction associated with the adopted instrument model.

In practice, the integral is evaluated numerically on discrete wavelength and pseudo-wavelength grids, yielding a linear mapping between the sampled spectral photon distribution and the internally calibrated sampled spectrum. The resulting sampled spectrum is then projected onto the basis functions adopted for the continuous XP spectra, providing a coefficient representation that is directly comparable with the published \gaia XP data products (see Section~\ref{sec:simulate}).

\subsection{Epoch spectra}
\label{sec:epoch-spectra}

In addition to the mean spectra, \gdr4 provides approximately 121 billion XP epoch spectra corresponding to individual transits. These data can be used to study changes in the spectra of sources that vary in time, but they differ from the mean spectra in how they are calibrated and used.

The epoch spectra are only partially calibrated. The pre-processing converts the samples from analogue-to-digital units to electrons, removes the electronic bias, mitigates the background, and applies the dispersion calibration and the along-scan and across-scan geometric calibrations. The resulting samples are published on a pseudo-wavelength grid \citep{DR4-DPACP-288, DR4-DPACP-282}.

Calibrating an epoch spectrum would require inverting the internal instrument model. This is not possible in practice. First, the estimated instrument model coefficients are noisy; inversion is a highly non-linear transformation of these estimates and would introduce large systematic errors. Second, the instrument model matrix is not sufficiently constrained for many observing configurations and is not necessarily invertible. In some configurations, the model spectrum must be evaluated at more positions than there are observed samples, leaving more unknowns than measurements. Epoch spectra obtained by attempting this inversion would therefore be unstable and would be dominated by systematic errors.

Nevertheless, the internal instrument model can and should be taken into account when using epoch spectra to study a particular source. This can be done by applying the instrument model to a source model as in the following equation:

\begin{equation}
    \vec{f} = \mathbf{A} \, \vec{h},
\end{equation}

where $\vec{f}$ is the array of observed samples for a given epoch spectrum, $\vec{h}$ is the model spectrum and $\mathbf{A}$ describes the transformation from the internal reference system to the instrument observing configuration (gate and window class), position in the focal plane (FoV, CCD row and AC coordinate), and time in which the epoch was observed.

The application of the instrument model to a source model produces predicted samples that can be compared with the observations. Different source models can be implemented to suit different types of sources. An example of this technique applied to a variable source is shown in \cite{DR4-DPACP-282}.

Each epoch spectrum has its own pseudo-wavelength sampling grid. The sample positions depend on the window centring and on the geometry and dispersion that are applicable to the observation configuration, location in the focal plane, and time. 

The released epoch data include the indices of samples rejected by the outlier detection used during the production of the mean spectra. The procedure distinguishes between rejected transits, for which all samples are masked, and individual rejected samples. Masked samples were excluded from the calibration and from the mean spectra but remain in the released epoch data.

Section~\ref{sec:epoch-functionality} describes the GaiaXPy functions for loading these data, evaluating \(\mathbf{A}\), and fitting source models in the observation space.

\subsection{Additional functionality}
 
\subsubsection{Cholesky decomposition}
\label{sec:cholesky}

GaiaXPy provides functionality for computing the inverse of the lower Cholesky factor of the rescaled covariance matrix for the XP coefficients. The GaiaXPy API calls this factor the inverse square-root covariance matrix. GaiaXPy uses this factor to calculate chi-squared while accounting for the uncertainties and correlations of the XP coefficients. Denoting the coefficient correlation matrix by \(\mathbf{R}_{s,X}\), the published per-coefficient uncertainties by \(\boldsymbol{\sigma}_{s,X}\), and the standard deviation of the least-squares fit residuals that produced the coefficients by \(\sigma^{\mathrm{LSQ}}_{s,X}\), the diagonal matrix of rescaled coefficient uncertainties is defined as

\begin{equation}
    \mathbf{D}_{s,X}
    =
    \mathrm{diag}\!\left(
    \frac{\boldsymbol{\sigma}_{s,X}}{\sigma^{\mathrm{LSQ}}_{s,X}}
    \right),
\end{equation}

where \(s\) identifies the source and \(X\in\{\mathrm{BP},\mathrm{RP}\}\) identifies the photometer. The covariance matrix is then

\begin{equation}
    \mathbf{C}_{s,X}
    =
    \mathbf{D}_{s,X}
    \mathbf{R}_{s,X}
    \mathbf{D}_{s,X}.
\end{equation}

The correlation matrix is decomposed as

\begin{equation}
    \mathbf{R}_{s,X}
    =
    \mathbf{L}_{s,X}
    \mathbf{L}_{s,X}^{\mathsf{T}},
\end{equation}

where \(\mathbf{L}_{s,X}\) is lower triangular. The lower Cholesky factor of \(\mathbf{C}_{s,X}\) is therefore \(\mathbf{D}_{s,X}\mathbf{L}_{s,X}\). Its inverse is

\begin{equation}
    \mathbf{A}_{s,X}
    =
    \mathbf{L}_{s,X}^{-1}
    \mathbf{D}_{s,X}^{-1}.
\end{equation}

The inverse covariance matrix is then obtained from

\begin{equation}
    \mathbf{C}_{s,X}^{-1}
    =
    \mathbf{A}_{s,X}^{\mathsf{T}}
    \mathbf{A}_{s,X}.
\end{equation}

The same factor can also be used to calculate a chi-squared statistic for the rescaled covariance. Given a residual vector

\begin{equation}
    \boldsymbol{r}_{s,X}
    =
    \boldsymbol{c}_{s,X}^{\mathrm{obs}}
    -
    \boldsymbol{c}_{s,X}^{\mathrm{mod}},
\end{equation}

GaiaXPy first computes

\begin{equation}
    \boldsymbol{x}_{s,X}
    =
    \mathbf{A}_{s,X}\boldsymbol{r}_{s,X},
\end{equation}

and evaluates

\begin{equation}
    \chi^2_{s,X}
    =
    \boldsymbol{x}_{s,X}^{\mathsf{T}}
    \boldsymbol{x}_{s,X}
    =
    \left\lVert
    \mathbf{A}_{s,X}\boldsymbol{r}_{s,X}
    \right\rVert^2.
\end{equation}

The residual vector must be one-dimensional and contain the same number of elements as each dimension of the inverse square-root covariance matrix. The dimensions may differ between photometers and data releases, allowing the functionality to be applied to both DR3 and DR4 XP continuous spectra.

Section~\ref{sec:cholesky-implementation} describes the corresponding functions and return values.

\subsubsection{Dispersion function}
\label{sec:dispersion}

The mean and epoch XP spectra are represented internally as functions of pseudo-wavelength. The relation between pseudo-wavelength and physical wavelength is defined independently for each photometer by its dispersion relation. Denoting this relation for photometer \(X\) by \(D_X\), the two coordinates are related by

\begin{equation}
    \lambda = D_X(u),
    \qquad
    u = D_X^{-1}(\lambda),
\end{equation}

where \(u\) is the pseudo-wavelength and \(\lambda\) is the physical wavelength. Because BP and RP have different dispersion relations, the conversion must be performed using the relation corresponding to the relevant photometer.

Section~\ref{sec:dispersion-implementation} describes the release-dependent dispersion functions and their valid coordinate ranges.

\section{Design and data interfaces}
\label{sec:design}

\subsection{Package overview}

GaiaXPy is distributed as open-source software under the BSD 3-Clause licence and is developed alongside the \gaia data releases to provide users with an officially supported implementation of the algorithms required to work with \gaia XP spectra. The package follows a modular architecture facilitating maintenance, extensibility, and support for multiple \gaia releases.

The package provides a consistent interface across its core functionalities, allowing users to operate on \gaia XP spectra regardless of whether the input is provided as local files, \texttt{pandas.DataFrame} objects, \gaia source identifiers, or data retrieved from the \gaia Archive. Likewise, results can be returned as \texttt{pandas.DataFrame} objects and written to several commonly used astronomical data formats.

\begin{figure*}
    \centering
    \includegraphics[width=\textwidth]{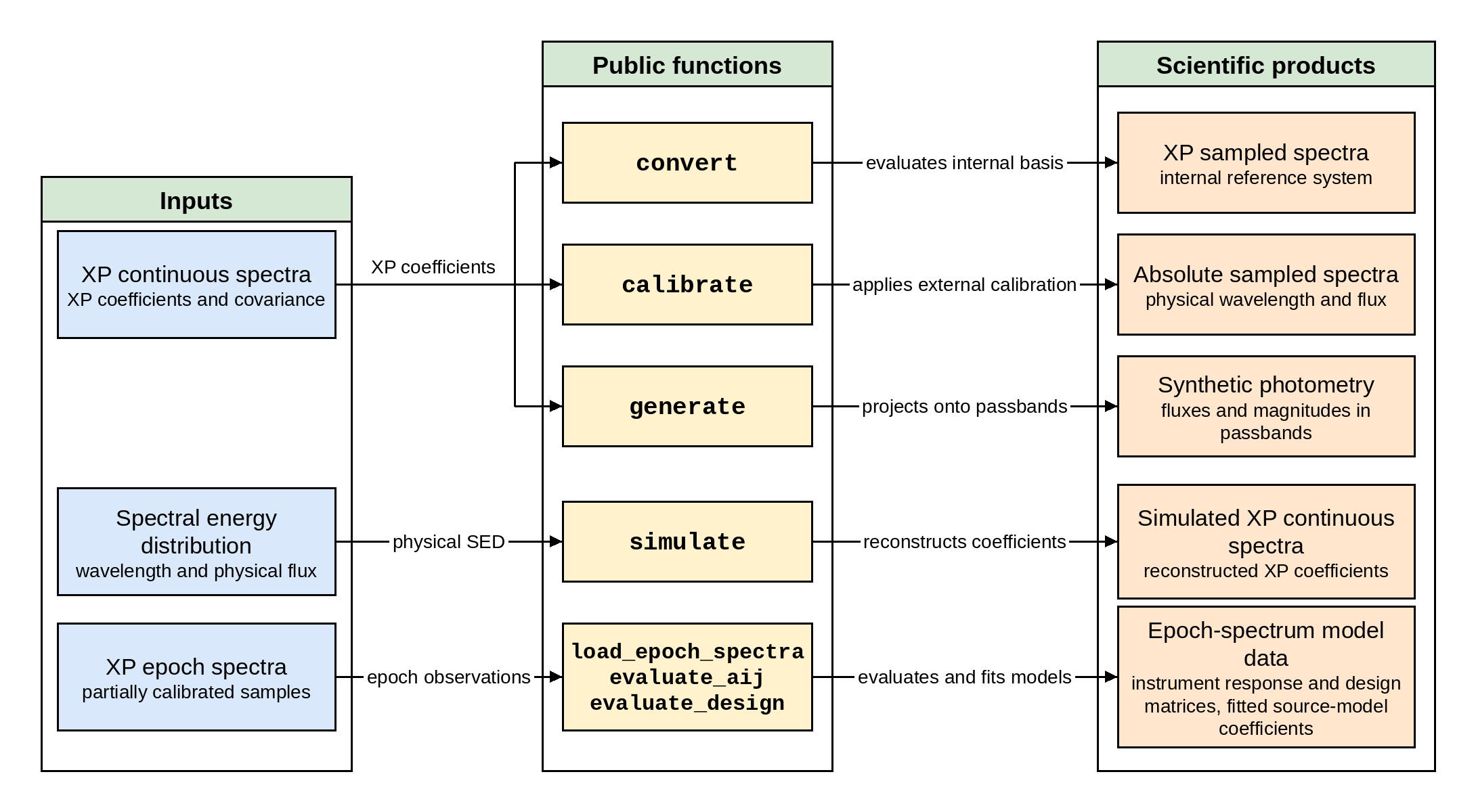}
    \caption{Inputs, scientific operations, and outputs supported by GaiaXPy. Supporting utilities, such as spectra plotting, are omitted for clarity.}
    \label{fig:package_overview}
\end{figure*}

Figure~\ref{fig:package_overview} summarises the main capabilities of GaiaXPy and the flow of data through the package.

\subsection{Software architecture}

GaiaXPy follows a modular architecture that separates data access and validation, scientific processing, configuration resources, and output generation. The package exposes a set of high-level functions through its public interface, while the operations required to read, validate, process, and export the data are delegated to specialised internal components. This separation allows the scientific algorithms to operate independently of the original input format and of the format selected for the output.

\subsubsection{Input layer}
The input layer provides a common entry point for the data accepted by the package. It identifies the input type, retrieves data from the \gaia Archive when source identifiers or ADQL queries are supplied, parses local files, and validates in-memory data structures. The resulting data are transformed into the internal structures expected by the requested scientific operation. Consequently, the core algorithms do not need to implement separate processing paths for each supported input format.

\subsubsection{Core algorithms}
The scientific processing layer contains the implementations of the principal GaiaXPy operations. Separate components perform the conversion of continuous spectra into sampled spectra in the internal reference system, their calibration into the absolute reference system, the computation of synthetic photometry, and the simulation of \gaia XP mean spectra. For epoch spectra, GaiaXPy provides tools to load epoch spectra as obtained from the \gaia Archive, evaluate the instrument model for each observation, and construct design matrices. These components use shared spectrum representations and numerical utilities, including functionality for covariance handling and transformations between wavelength and pseudo-wavelength. The algorithms themselves are described in Section~\ref{sec:background}.

\subsubsection{Configuration files}
The numerical operations performed by GaiaXPy rely on a set of release-dependent configuration resources that describe the calibration products associated with a particular \gaia data release. These resources include the basis functions and transformation matrices used to reconstruct and sample continuous spectra, the configuration required to combine the BP and RP spectra into a single continuous spectrum, and the definitions of photometric systems, including passbands, zero points, and standardisation parameters.

Rather than embedding these calibration products within the scientific algorithms, GaiaXPy accesses them through a configuration dispatcher that automatically selects the appropriate resources for the requested data release and operation. This separation between algorithms and calibration data allows the same implementation to operate transparently on different \gaia releases, simplifies the incorporation of updated calibration products, and enables new photometric systems or future data releases to be supported with minimal changes to the core software.

\subsubsection{Output layer}
After processing, the output layer constructs the data to be returned by the public functions and, when requested, saves this data to an output file. This layer is responsible for organising the computed quantities and associated metadata into the appropriate output structures, while keeping file-format-specific operations separate from the scientific algorithms. This design ensures that a given operation produces scientifically equivalent results regardless of whether they are returned in memory or written to a supported file format.

\begin{figure*}
    \centering
    \includegraphics[width=\textwidth]{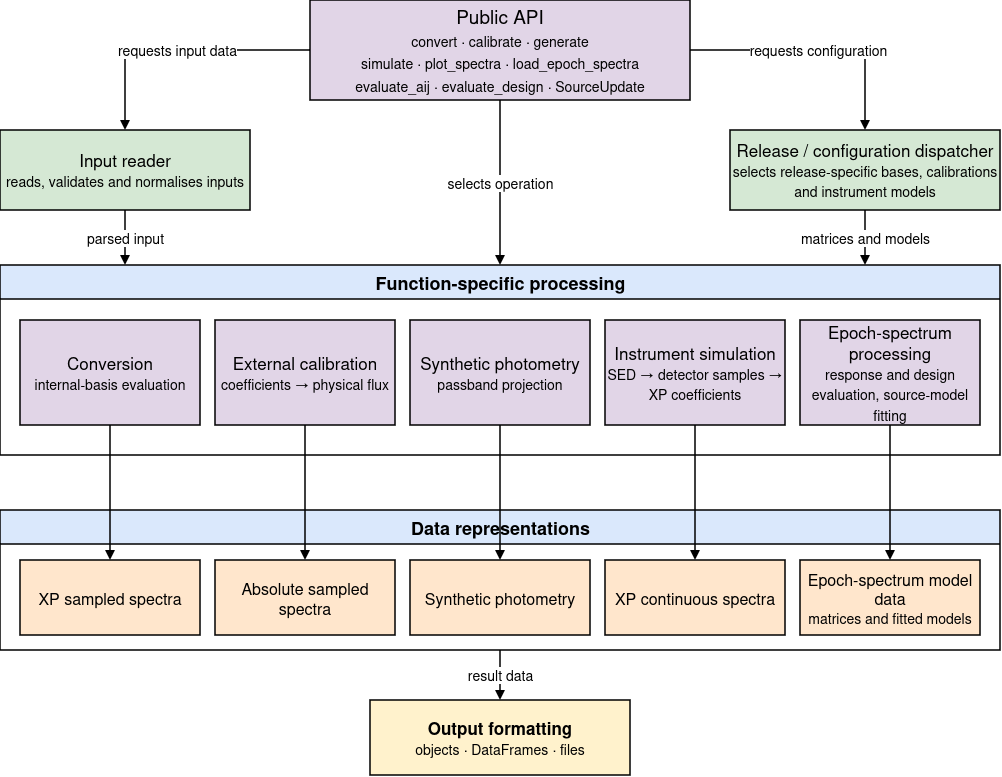}
    \caption{Overview of the GaiaXPy software architecture and the interaction between its main components for input handling, scientific processing, configuration selection, and output generation.}
    \label{fig:package_architecture}
\end{figure*}

\subsection{Input and output interfaces}

\subsubsection{Supported input formats}

GaiaXPy has been designed to operate with the data products distributed through the \gaia Archive. The package accepts the standard file formats available from the \gaia Archive, including CSV, ECSV, FITS, and XML (VOTable), as well as Parquet files used for bulk data distribution in DR4. These formats may also be read from gzip-compressed files. ZIP archives downloaded from the \gaia Archive can be passed directly to GaiaXPy, which automatically concatenates the tables if necessary before processing. In addition, the functions responsible for loading and processing \gaia mean or epoch spectra accept \texttt{pandas.DataFrame} objects, lists and tuples of \gaia source identifiers, and ADQL queries, in which case the package retrieves the corresponding data directly from the main \gaia archive at ESAC. The \texttt{simulate} function accepts local files in the standard file formats and \texttt{pandas.DataFrame} objects.

\begin{table}
\centering
\caption{Supported GaiaXPy input sources.}
\label{tab:input_formats}
\begin{tabular}{@{}p{0.35\columnwidth}p{0.55\columnwidth}@{}}
\toprule
\textbf{Data source} & \textbf{Supported input} \\
\midrule
File downloaded from Archive & E/CSV, FITS, Parquet, VOTable, gzip-compressed files, ZIP archives \\
Python workflow & \texttt{pandas.DataFrame} \\
Programmatic retrieval from Archive & List of source IDs, ADQL query \\
\bottomrule
\end{tabular}
\end{table}

\subsubsection{Output format}

The \texttt{convert}, \texttt{calibrate}, \texttt{generate}, \texttt{simulate}, \texttt{evaluate\_aij}, and \texttt{evaluate\_design} functions return their main results as a \texttt{pandas.DataFrame}. The \texttt{convert}, \texttt{calibrate}, and \texttt{simulate} functions also return the associated sampling grid as a NumPy array. The \texttt{load\_epoch\_spectra} function returns epoch spectra grouped by source identifier. The dispersion functions \texttt{pwl\_to\_wl} and \texttt{wl\_to\_pwl} return a Python float for scalar input and a NumPy array for list or array input.

The \texttt{convert}, \texttt{calibrate}, \texttt{generate}, and \texttt{simulate} functions can write their results as CSV, ECSV, FITS, Parquet, or XML (VOTable) files for use in data-processing pipelines and tools such as TOPCAT. Gzip-compressed files (\texttt{.gz}) and ZIP archives (\texttt{.zip}) are input-only options. The epoch-spectrum functions return their results in memory.

\subsubsection{Output metadata}
\label{sec:output-metadata}

Results produced by \texttt{convert}, \texttt{calibrate}, \texttt{generate}, \texttt{simulate}, \texttt{evaluate\_aij}, and \texttt{evaluate\_design} include metadata describing how they were generated. This records the GaiaXPy version, \gaia data release, operation performed, and the configuration files used. Where available, the metadata associated with those configuration files includes their versions and bibliographic references. Function-specific information, such as the photometric systems, standardisation relations, uncertainty corrections, or instrument calibrations used, is also recorded when applicable.

For results returned as a \texttt{pandas.DataFrame}, this information is available through \texttt{data.attrs['gaiaxpy\_metadata']}. When results are written to ECSV, FITS, XML/VOTable, or Parquet, the metadata is stored in the output file. CSV output instead uses a companion file named \texttt{<output\_file>\_metadata.csv}. Metadata from any supported output format can be read using the function \texttt{gaiaxpy.output.read\_output\_metadata}.

\section{Scientific functionality}
\label{sec:functionality}

GaiaXPy exposes its principal scientific operations through a set of high-level functions. The functions \texttt{convert}, \texttt{calibrate}, and \texttt{generate} operate on the continuous XP spectra published in the \gaia Archive, while \texttt{simulate} operates on externally supplied spectral energy distributions. For epoch spectra, GaiaXPy provides \texttt{load\_epoch\_spectra}, \texttt{evaluate\_aij}, and \texttt{evaluate\_design}, as well as interfaces for fitting source models to the observed samples. Additional functionality includes coefficient covariance and chi-squared calculations, transformations between wavelength and pseudo-wavelength, and the visualisation of sampled spectra through \texttt{plot\_spectra}.

The following subsections describe the purpose, input requirements, output, and principal options of these operations, whose scientific background was introduced in Section~\ref{sec:background}.

\subsection{Evaluation in the internal reference system}
\label{sec:convert}

The \texttt{convert} function evaluates the published XP mean continuous spectra on a pseudo-wavelength sampling grid as described in Section~\ref{sec:internal-evaluation}. By default, GaiaXPy evaluates both \gdr3 and DR4 spectra at 600 equally spaced pseudo-wavelength positions spanning the interval from 0 to 60, including both endpoints. Alternatively, users may provide a custom pseudo-wavelength grid through the \texttt{sampling} argument. A custom grid must be a sorted, one-dimensional array of pseudo-wavelength positions within \([-10,70]\).

The output includes the BP and RP sampled fluxes and their errors. Setting \texttt{with\_correlation=True} also includes the packed correlations between output samples and the standard deviation of the input least-squares solution. The default is \texttt{False}.

The DR4 coefficient correction is controlled by \texttt{input\allowbreak{}\_correction} (Section~\ref{sec:coefficient-correction}). Set \texttt{save\_file=False} to return the spectra and sampling without writing them to disk. To retain only the recommended basis functions, set \texttt{truncation=True} (Section~\ref{sec:truncation}).

A representative workflow for evaluating XP spectra in the internal reference system is presented in Section~\ref{sec:workflow-convert}.

\subsection{External calibration}
\label{sec:calibrate}

The \texttt{calibrate} function implements the external calibration described in Section~\ref{sec:external-calibration}. It reconstructs externally calibrated XP spectra from the continuous representations published in the \gaia Archive. Unlike \texttt{convert}, which evaluates the spectra in the internal XP reference system, \texttt{calibrate} expresses the result as physical flux as a function of wavelength.

The BP and RP contributions are combined in their overlap region using the appropriate weighting scheme, producing a single sampled spectrum for each source. The output contains the wavelength sampling, calibrated fluxes, and their associated uncertainties. GaiaXPy propagates the uncertainty information associated with the XP coefficients to the sampled spectrum and, when the \texttt{with\_correlation} argument is set to \texttt{True}, returns its correlation information. The off-diagonal elements of the symmetric correlation matrix are stored compactly as a one-dimensional array containing its lower triangle. 

The default grids span 336--1020~nm, including both endpoints, with 2~nm spacing for DR3 (343 samples) and 1~nm spacing for DR4 (685 samples). For a custom grid, the \texttt{sampling} argument accepts a strictly increasing array of at least two wavelengths within 330--1050~nm. The default inverse basis set for both releases is \texttt{basic}. For DR4, an explicit wavelength grid also makes the \texttt{value\_added} and \texttt{smooth} inverse basis sets available through \texttt{basis\_type} \citep{DR4-DPACP-287}. Section~\ref{sec:workflow-calibrate} provides an example.

\subsection{Synthetic photometry}
\label{sec:generate}

The \texttt{generate} function computes synthetic photometry directly from \gaia XP continuous spectra as described in Section~\ref{sec:synthetic-photometry}. Rather than first evaluating an externally calibrated spectrum on a wavelength grid, GaiaXPy applies the passband integration matrices defined for the selected photometric system to the BP and RP coefficient vectors. Their contributions are combined using the BP/RP merge weights configured for each passband.

GaiaXPy provides a collection of predefined photometric systems, each containing one or more passbands and the configuration required to calculate the corresponding fluxes and magnitudes. Users select one or more systems through the \texttt{photometric\_system} argument. Additional systems can be registered with \texttt{load\_additional\_systems}, allowing photometry to be generated for user-supplied passband configurations.\footnote{For example, the Filter Profile Service of the Spanish Virtual Observatory (SVO FPS; \url{https://svo2.cab.inta-csic.es/svo/theory/fps/}) provides the inverse basis functions needed to compute DR3 XP synthetic photometry for all passbands in its repository that fall within the XP wavelength range. A similar service is expected to be offered for DR4 XP synthetic photometry. Production of DR4 inverse basis functions for additional sets of passbands may be considered upon request, by raising an issue at \url{https://github.com/gaia-dpci/GaiaXPy/issues}.}

For every source and passband, the output contains the synthetic flux, flux error, and magnitude. The coefficient covariance information is propagated through the passband integration and BP/RP merging operations to obtain the flux errors. Columns from the input data may also be retained through the \texttt{additional\_columns} argument.

For some photometric systems, GaiaXPy also provides standardised synthetic photometry. Standardisation consists of correcting raw XP synthetic photometry to reproduce, with the highest possible fidelity, an existing photometric system as defined by a reference sample of photometric standard stars. The standardisation procedure adopted in DR4 differs from that used in DR3, with implications for the colour and magnitude ranges over which standardised XP synthetic photometry can be obtained \citep[see][for details and discussion]{DR4-DPACP-286}.

When a system with standardisation rules is selected, GaiaXPy applies them automatically. Depending on the system and \gaia release, these may include flux-bias corrections, DR3 colour equations, or DR4 polynomial standardisation. DR4 systems with configured validity ranges also return columns indicating whether the photometry lies within those ranges. For DR4 standardised photometric systems, photometry is masked outside the configured colour and magnitude validity ranges. In \cite{DR3-DPACP-93} an empirical calibration aimed at providing reliable uncertainties associated to synthetic fluxes was introduced. The same kind of calibration has been provided also for DR4 synthetic photometry. In both cases the empirical correction is activated by setting \texttt{error\_correction=True}. Correction tables are not available for all photometric systems. When error correction is enabled, GaiaXPy issues a warning for each selected system for which the correction is unavailable.

As with the other principal GaiaXPy operations, the generated photometry is returned as a \texttt{pandas.DataFrame} and may optionally be written to a supported output format.

Section~\ref{sec:workflow-generate} illustrates how to select raw and standardised systems and how to choose an alternative set of inverse bases.

\subsection{Simulation}
\label{sec:simulate}

The \texttt{simulate} function produces simulated \gdr4 XP continuous spectra from externally supplied spectral energy distributions as described in Section~\ref{sec:simulation}. The input contains a unique source identifier and an array of flux samples for each source, expressed in \(\mathrm{W\,nm^{-1}\,m^{-2}}\), together with a common wavelength sampling in nanometres. Inputs may be supplied as a local file or a \texttt{pandas.DataFrame}.

Each input spectrum is rebinned onto the wavelength grids used by the simulator and evaluated with an ensemble of BP and RP instrument models \citep{DR4-DPACP-287}. The mean coefficients obtained from the ensemble form the simulated continuous spectrum, while the variation between the ensemble members is used to derive the coefficient errors and correlations. Users may simulate both photometers or select BP or RP individually through the \texttt{band} argument.

The function returns a \texttt{pandas.DataFrame} containing the simulated coefficients, coefficient errors, coefficient correlations, number of parameters, and standard deviation for each selected photometer. The supplied wavelength sampling is returned alongside the table.

To enable direct comparison with the coefficients published in the \gaia Archive, GaiaXPy subtracts the DR4 coefficient correction (Section~\ref{sec:coefficient-correction}) from the simulated coefficients before returning or saving the results.

A correction vector is selected based on the value of the first simulated coefficient and subtracted from the simulated coefficients. If the subtraction moves the first coefficient into a different bin, GaiaXPy selects the correction vector corresponding to the new bin and subtracts it from the original simulated coefficients instead. As this procedure is repeated at most once, the subtraction only approximately reverses the input correction, and small differences may arise near the correction bin boundaries.

Simulation is currently available only for DR4. The results may be returned in memory or written in any of the supported output formats.

\subsection{Epoch spectra}
\label{sec:epoch-functionality}

GaiaXPy provides functions for working with the partially calibrated epoch spectra through the forward-modelling approach described in Section~\ref{sec:epoch-spectra}. The observations may be supplied as local files or \texttt{pandas.DataFrame} objects, or retrieved from the \gaia Archive using source identifiers or an ADQL query. The \texttt{load\_epoch\_spectra} function converts the input into BP and RP epoch-spectrum objects grouped by source identifier, retaining the observing configuration and masked-sample information required by the subsequent calculations. The corresponding DR4 instrument calibrations are loaded separately with \texttt{load\_calibration\_libraries}.

Two complementary interfaces are available for applying the instrument model. The first exposes the matrices directly. For each transit, \texttt{evaluate\_aij} selects the calibration associated with its observing configuration and evaluates the BP and RP instrument-response matrices. The returned table contains one row per source and transit, with the response matrices in \texttt{bp\_a\_ij} and \texttt{rp\_a\_ij} and the pseudo-wavelength positions required by those matrices. The \texttt{evaluate\_design} function evaluates the DR4 XP basis functions at those positions and adds the design matrices in \texttt{bp\_design} and \texttt{rp\_design} to the table. Each function can process multiple sources in a single call, handling BP and RP wherever observations are available. For each photometer, the product of the instrument-response matrix, design matrix, and the corresponding coefficient vector $\boldsymbol{b}$ predicts the flux samples observed in that epoch. These matrices can therefore be incorporated into a fitting procedure selected by the user.

The second interface fits source models supplied through the \texttt{SourceModel} abstraction. A \texttt{LinearSourceModel} represents the internally calibrated spectrum as a linear combination of user-supplied basis functions. Its coefficients are shared between epochs, although the basis functions themselves may depend on epoch information. An \texttt{EpochScaledBasesModel} instead fits a common spectral shape together with an independent scale factor for each epoch.

\texttt{SourceUpdate} propagates the selected source model through the calibration applicable to every epoch and fits its parameters to the observed samples. Samples marked as outliers are excluded from the fit, as are epochs for which no matching calibration is available or with too few unmasked samples. The fitted model can be used either to predict fluxes in the system of the observed epoch spectra or to sample the spectrum in the mean internal instrument system. This sampling does not place the result on an externally calibrated wavelength or physical-flux scale.

Section~\ref{sec:workflow-epoch} provides an example of how to use both interfaces.

\subsection{Coefficient covariance and chi-squared}
\label{sec:cholesky-implementation}

The Cholesky subpackage implements the operations in Section~\ref{sec:cholesky}. The public function \texttt{get\_\allowbreak{}inverse\_\allowbreak{}square\_\allowbreak{}root\_\allowbreak{}covariance\_\allowbreak{}matrix}  computes the inverse Cholesky factor \(\mathbf{A}_{s,X}\), and \texttt{get\_inverse\_covariance\_matrix} computes \(\mathbf{A}_{s,X}^{\mathsf T}\mathbf{A}_{s,X}\). Both accept DR3 or DR4 mean spectra. For one source and a single selected photometer, the result is a matrix. For multiple sources or both photometers, it is a table containing the matrices by source and photometer. The function \texttt{get\_chi2} takes one inverse Cholesky factor and its corresponding coefficient residual vector.

\subsection{Wavelength and pseudo-wavelength}
\label{sec:dispersion-implementation}

The functions \texttt{pwl\_to\_wl} and \texttt{wl\_to\_pwl} apply the transformations in Section~\ref{sec:dispersion}. The functions \texttt{pwl\_range} and \texttt{wl\_range} report the valid coordinate intervals for a selected photometer and release. Section~\ref{sec:workflow-dispersion} gives an example.

\subsection{Visualisation}
\label{sec:plot-spectra}

The \texttt{plot\_spectra} function is provided as a convenient interface for quick visualisation of spectra produced by \texttt{convert}, and \texttt{calibrate}. It  allows spectra to be inspected without requiring users to construct plots directly from the returned data structures.

Multiple spectra may be displayed in the same figure, and users may select the sources to be plotted. Depending on the input, the horizontal axis represents either pseudo-wavelength in the internal reference system or wavelength in the externally calibrated system. The corresponding sampled values are shown on the vertical axis, with units determined by the type of spectrum being plotted.

Flux errors may optionally be displayed alongside the sampled spectra.

Axis labels use regular text by default. Setting \texttt{use\_tex=True} renders them using LaTeX, provided that a working LaTeX installation is available.

\section{Software engineering}
\label{sec:engineering}

\subsection{Package architecture}
\label{sec:architecture}

GaiaXPy~3.0.0 requires Python~3.11 or later. It uses NumPy~\citep{harris2020array} and SciPy~\citep{gaiaxpy-scipy2020} for numerical calculations, and pandas~\citep{pandas} for tabular data. Pandas, Astropy~\citep{gaiaxpy-astropy2013,gaiaxpy-astropy2018,gaiaxpy-astropy2022} and PyArrow~\citep{gaiaxpy-pyarrow-project} handle file I/O. GaiaXPy uses Astroquery~\citep{gaiaxpy-astroquery2019} for \gaia Archive access, h5py~\citep{gaiaxpy-h5py-project} to read the epoch calibration library, and Matplotlib~\citep{gaiaxpy-matplotlib2007} for plotting. Section~\ref{sec:release-configuration} explains how GaiaXPy selects the configuration files for each \gaia data release.

GaiaXPy is implemented as a modular Python package organised around a small set of high-level scientific operations. Its public interface exposes the functions: \texttt{calibrate}, \texttt{convert}, \texttt{generate}, \texttt{simulate} and \texttt{plot\_spectra}. It also provides tools for working with XP epoch spectra: \texttt{load\_epoch\_spectra}, \texttt{evaluate\_aij} and \texttt{evaluate\_design}. Additional supporting functionality includes uncertainty analysis, photometric-system management, and conversion between wavelength and pseudo-wavelength. These workflows can be accessed without requiring users to interact directly with the internal classes or configuration resources.

The principal processing functions follow a common workflow. An input layer first identifies the supplied data source, reads the required columns, and converts the data into a common internal representation. The appropriate release-dependent configuration is then selected, after which the relevant scientific transformation is applied independently to each input source.
Finally, the results are assembled into a consistent tabular representation and may either be returned in memory or written to a supported output format.

GaiaXPy accepts several forms of input through this shared interface. XP continuous spectra may be supplied as files downloaded from the \gaia Archive, as \texttt{pandas DataFrames}, through an ADQL query, or as lists or tuples of \gaia source identifiers to be retrieved from the Archive. The input-reading layer handles differences between serialised array representations, validates the presence of the columns required by the selected operation, and reconstructs the coefficient and covariance information needed by the scientific processing modules. This separation allows the calibration, conversion, and photometry algorithms to operate independently of the original data format.

Internally, spectra and photometric measurements are represented by specialised classes that encapsulate their numerical data and associated uncertainties.
Classes representing continuous XP spectra reconstruct coefficient covariance matrices from the quantities provided in the \gaia data products and optionally truncate the coefficient expansion. Sampled-spectrum and synthetic-photometry classes then apply the relevant linear transformations and propagate these covariances to their outputs. The public functions coordinate these objects and convert their results into tables rather than exposing the internal representations directly.

Input/output handling, configuration selection, scientific transformations, and visualisation are implemented as separate package components. In particular, the common input and output layers are shared by the principal workflows, while dedicated modules contain the algorithms for external calibration, internal sampling, synthetic photometry, simulation, and epoch-spectrum processing, alongside supporting utilities such as plotting. This organisation limits duplication between operations and allows new data formats, calibration models, or photometric systems to be introduced without substantially changing the public interface.

The package uses lazy loading for its top-level public objects. Consequently, importing \texttt{gaiaxpy} does not immediately load the scientific modules and their associated resources; these are imported when the corresponding functionality is first accessed. This reduces the initial import time, particularly for users who require only a subset of the package. It is especially useful when generating synthetic photometry, as the package loads only the configuration for the requested systems on demand.

\subsection{Configuration and support for multiple \gaia releases}
\label{sec:release-configuration}

GaiaXPy version~3.0.0 adds support for \gdr{4} XP mean and epoch data while maintaining the functionality provided by previous versions for \gdr{3} XP continuous mean spectra. Operations supported by both releases share a common interface, with differences handled through release-dependent configuration resources distributed with the package.

In the case of a local file with input mean spectra, GaiaXPy determines the release associated with the data primarily from their \texttt{solution\_id} values. When this column is unavailable, the release can instead be inferred from the numbers of BP and RP coefficients: DR3 mean spectra contain 55 coefficients for each photometer, whereas DR4 mean spectra contain 51 BP and 55 RP coefficients. The \texttt{release} argument is required for \gaia Archive retrieval by source ID or ADQL. If a release is supplied explicitly, GaiaXPy verifies that it is consistent with the input data and reports an error when the two do not agree. This validation prevents calibration resources for one release from being inadvertently applied to spectra from another release.

A central configuration-dispatch mechanism maps the selected release and scientific operation to the appropriate package resources. These include the basis definitions, dispersion relations, instrument-response models, external-calibration matrices, photometric-system definitions, and error correction tables. Figure~\ref{fig:package_architecture} shows where this dispatcher fits into the processing workflow. The processing functions consequently operate through a release-independent interface while receiving the numerical resources required for the relevant data products.

This separation is particularly important because the XP continuous-spectrum representation changed between releases. DR3 spectra are represented using Hermite functions, while DR4 adopts cubic B-spline bases and uses different BP and RP instrument models. The configuration layer isolates these differences from the higher-level workflows: spectrum calibration, internal sampling, and synthetic photometry automatically select the corresponding basis evaluations and projection matrices.

Synthetic-photometry configurations are also release-specific. Although many photometric systems are available for both releases, their projection matrices, zero-points, merge weights, standardisation relations, and uncertainty corrections must be consistent with the XP basis and external-calibration model of the selected release. GaiaXPy therefore associates each photometric-system definition with a particular release and checks that it matches the supplied spectra.

For example, \texttt{convert} uses the identified release to select the bundled basis configuration. It evaluates the DR3 Hermite basis or the DR4 cubic B-spline basis on the requested pseudo-wavelength grid and uses those evaluations to reconstruct the sampled spectrum. With \texttt{generate}, the user chooses a release-specific photometric system. For example, \texttt{DR3\_SDSS} and \texttt{DR4\_SDSS} provide SDSS synthetic photometry for their respective XP representations. GaiaXPy checks that the selected system matches the release of the spectra before applying its passband projection matrices. The output metadata records the release and configuration files used (Section~\ref{sec:output-metadata}).

Release-dependent corrections are applied at defined stages of the processing workflow. In particular, GaiaXPy can apply corrections to DR4 input coefficients before calibration, conversion, or synthetic-photometry generation, and can apply corrections to the uncertainties of synthetic photometry. Keeping these corrections in external configuration tables allows calibration updates to be incorporated without changing the public processing interface.

Not all functionality is necessarily available for every release. The simulator, for example, is introduced for DR4 and depends specifically on the DR4 external-calibration instrument-model ensemble. Similarly, XP epoch spectra are first published in \gdr4, therefore the functionality is not applicable to earlier releases. GaiaXPy reports an error when an operation or configuration is requested for a release for which it is not defined.

\subsection{Testing and validation}
\label{sec:validation}

GaiaXPy is accompanied by an automated test suite covering both its scientific calculations and its supporting software infrastructure. The tests are implemented using \texttt{pytest} and exercise the public processing workflows as well as lower-level components such as configuration selection, input parsing, covariance reconstruction, release identification, corrections, and output serialisation.

Numerical regression tests compare the results of the principal scientific operations with stored reference products. Separate reference cases are provided for the external calibration and internal sampling of DR3 and DR4 spectra, synthetic-photometry generation, standardisation and error corrections, and the DR4 simulator. These comparisons include sampled fluxes, uncertainties, coefficient vectors, and covariance matrices.

The test data include spectra with missing BP measurements and other incomplete inputs, allowing the behaviour of the processing functions to be checked when only one photometer is available or when values are unavailable. Additional tests cover coefficient truncation, custom sampling grids, BP-RP merging, multiple photometric systems, user-provided system definitions, and release-specific corrections. Invalid configurations and combinations of data from incompatible releases are tested to ensure that they produce informative errors rather than silently applying unsuitable calibration resources.

Input and output handling is tested independently of the scientific transformations. Equivalent products represented in the supported tabular and astronomical formats are read and compared after conversion to the common internal representation. Gzip-compressed inputs are compared with their uncompressed equivalents, and ZIP archives containing \gaia Archive tables are tested through the same input workflow. The serialised outputs of the processing workflows are similarly compared with reference files, testing both their numerical contents and their expected structure. Archive-dependent tests are identified with a custom \texttt{pytest} marker, allowing them to be deselected so that the remainder of the suite can be successfully executed without network access.

The simulator is tested by propagating representative input SEDs through selected BP and RP instrument-model realisations and comparing the resulting coefficient vectors and covariance matrices with stored reference solutions. The plotting interface is also tested in its individual- and multiple-spectrum modes for both externally and internally calibrated spectra. Tests for the epoch-spectrum functionality cover input loading, selection and evaluation of the instrument model for individual transits, construction of the corresponding design matrices, and fitting source models with \texttt{SourceUpdate}.

Additionally, GaiaXPy is developed as an open-source project hosted on GitHub, where all source code, documentation, and issue tracking are publicly available. The repository employs continuous integration (CI) to automatically execute the test suite across the supported Python versions and operating systems for every change. This ensures that new developments do not introduce regressions and helps maintain the reliability and reproducibility of the software between releases.

\subsection{Performance}
\label{sec:performance}

We benchmarked the principal GaiaXPy operations to characterise their execution times for different input sizes and file formats. The benchmarks cover the processing of XP mean spectra using \texttt{calibrate}, \texttt{convert}, and \texttt{generate}, the simulation of internally calibrated spectra using \texttt{simulate}, and the processing of epoch spectra.

All benchmarks were performed on a Linux system equipped with an Intel Core Ultra 7 265H processor (16 physical cores and 16 logical CPUs), 32~GiB of RAM, and a 1~TB SK hynix PC811 NVMe SSD, using Python 3.12.2 and GaiaXPy version~3.0.0. The file-input benchmarks used locally stored files. Each configuration was executed 20 times, preceded by an initial warm-up run that was excluded from the timing measurements. We report the median wall-clock execution time.

For \texttt{calibrate}, \texttt{convert}, and \texttt{generate}, the benchmarks used both DR3 and DR4 XP spectra, with input sizes ranging from 1 to 5,000 sources. For both \texttt{convert} and \texttt{calibrate}, the benchmarks were performed with  \texttt{with\_correlation=False} (the default). For \texttt{generate}, the \texttt{Gaia\_Vega} photometric system corresponding to each release was used. The \texttt{simulate} benchmarks used externally calibrated spectra, with input sizes ranging from 1 to 1,000 spectra. Epoch-spectrum benchmarks covered \texttt{load\_epoch\_spectra}, \texttt{evaluate\_aij}, and \texttt{evaluate\_design}, with workloads of up to 70,000 transits.

For the mean spectrum and simulation tests with in-memory inputs and outputs, the input spectra were supplied as \texttt{pandas.DataFrame} objects and the results were returned in memory only. Additional benchmarks measured execution times using different input and output file formats, including CSV, ECSV, FITS, Parquet, and VOTable, as well as gzip- and ZIP-compressed CSV input. These measurements include the corresponding file-reading or writing operations in addition to the scientific computations.

The benchmark results are presented in Appendix~\ref{app:performance}, including execution times as a function of input size and comparisons between the supported file formats.

\section{Example workflows}
\label{sec:workflows}

\subsection{Evaluating XP spectra in the internal reference system}
\label{sec:workflow-convert}

The \texttt{convert} function evaluates XP continuous spectra on a pseudo-wavelength sampling grid while retaining the internal reference system. The input may be supplied as a local file, a \texttt{pandas.DataFrame}, an ADQL query, or a list of \gaia source identifiers.

The following example evaluates spectra from a gzip-compressed ECSV file on a user-defined pseudo-wavelength grid:
\begin{lstlisting}[language=Python]
import numpy as np
from gaiaxpy import convert

pwl_sampling = np.linspace(0.0, 60.0, 300)

input_file = 'XP_CONTINUOUS.ecsv.gz'

converted_spectra, sampling = convert(
    input_file,
    sampling=pwl_sampling,
    save_file=False
)
\end{lstlisting}

The returned \texttt{pandas.DataFrame} contains the sampled fluxes and their uncertainties for each source. The accompanying NumPy array contains the pseudo-wavelength positions at which the spectra were evaluated. These fluxes remain in the internal XP reference system. If no sampling is supplied, GaiaXPy uses its default pseudo-wavelength grid.

\subsection{Calibrating XP spectra externally}
\label{sec:workflow-calibrate}

GaiaXPy can transform internally calibrated XP continuous spectra into
sampled spectra in the absolute wavelength and flux system. The input may be
provided as a local file, a \texttt{pandas.DataFrame}, or a list of \gaia source
identifiers. In the latter case, GaiaXPy retrieves the corresponding XP
continuous spectra from the \gaia Archive.

The following example calibrates two sources using the default wavelength
sampling:

\begin{lstlisting}[label={lst:calibrate}]
from gaiaxpy import calibrate

sources = [123456789 , '987654321'] # Source IDs as integers or strings of digits

calibrated_spectra, sampling = calibrate(
    sources,
    release="dr4"
)
\end{lstlisting}

The returned \texttt{pandas.DataFrame} contains the calibrated fluxes and their uncertainties for each source. The accompanying NumPy array contains the absolute wavelength sampling, expressed in nanometres, on which the spectra were evaluated.

A user-defined sampling can also be supplied when a different wavelength
grid is required:

\begin{lstlisting}[
label={lst:external-cal-user-defined-grid}
]
import numpy as np
from gaiaxpy import calibrate

custom_sampling = np.arange(330.0, 1050.0, 0.5)

calibrated_spectra, input_sampling = calibrate(
    sources,
    sampling=custom_sampling,
    release="dr4"
)
\end{lstlisting}

In this case, the calibrated spectra are evaluated on the supplied grid, and the same sampling is returned together with the results.

The returned sampling can be useful when the default sampling is used, but not as much when a custom sampling is used instead. If the returned sampling is not needed, it can be assigned to an underscore. Additionally, GaiaXPy saves the output file default; to avoid it, set \texttt{save\_file} to \texttt{False}: 

\begin{lstlisting}[
label={lst:external-cal-no-save}
]
import numpy as np
from gaiaxpy import calibrate

custom_sampling = np.arange(330.0, 1050.0, 0.5)

calibrated_spectra, _ = calibrate(
    sources,
    sampling=custom_sampling,
    release="dr4",
    save_file=False
)
\end{lstlisting}

To use the DR4 \texttt{value\_added} inverse basis set, supply an explicit wavelength grid and select the set through \texttt{basis\_type}. This example assumes the local file contains DR4 spectra:

\begin{lstlisting}
import numpy as np

input_file = "XP_CONTINUOUS_DR4.xml"
custom_sampling = np.linspace(330.0, 1050.0, 100)
calibrated_spectra, sampling = calibrate(
    input_file,
    sampling=custom_sampling,
    basis_type="value_added",
    save_file=False
)
\end{lstlisting}

\subsection{Converting between wavelength and pseudo-wavelength}
\label{sec:workflow-dispersion}

GaiaXPy provides release-specific dispersion functions for converting between pseudo-wavelength and wavelength coordinates. The photometer and \gaia release must be specified explicitly:

\begin{lstlisting}
from gaiaxpy import pwl_to_wl, wl_to_pwl

# Convert a BP pseudo-wavelength to wavelength in nm.
wavelength = pwl_to_wl(
    band="bp",
    pwl=30.0,
    release="dr4"
)

# Convert the wavelength back to BP pseudo-wavelength.
pseudo_wavelength = wl_to_pwl(
    band="bp",
    wl=wavelength,
    release="dr4"
)
\end{lstlisting}

Both functions also accept lists or NumPy arrays instead of a single float or integer.

\subsection{Generating synthetic photometry}
\label{sec:workflow-generate}

GaiaXPy can calculate synthetic photometry from a local table of XP mean spectra. Alternatively, it can retrieve the input spectra from the \gaia Archive given a list of source IDs or an ADQL query and an explicit value for \texttt{release}.

To see the available systems:

\begin{lstlisting}[label={lst:available-systems}]
from gaiaxpy import PhotometricSystem

PhotometricSystem.get_available_systems()

\end{lstlisting}

To generate synthetic photometry:

\begin{lstlisting}[label={lst:synthetic-photometry}]
from gaiaxpy import generate, PhotometricSystem

source_ids = [123456789, 987654321]
phot_sys = [
    PhotometricSystem.DR4_SDSS,
    PhotometricSystem.DR4_LSST
]

photometry = generate(
    source_ids,
    photometric_system=phot_sys,
    release="dr4"
)
\end{lstlisting}

The returned \texttt{pandas.DataFrame} contains the synthetic photometric measurements associated with each input source and each passband in the selected systems. As the parameter \texttt{save\_file} is \texttt{True} by default and the default output format is CSV, this will also save the data in the returned \texttt{pandas.DataFrame} to a CSV file.

The following example lists the DR4 systems and selects raw and standardised SDSS photometry in separate calls.

\begin{lstlisting}[label={lst:synthetic-photometry-std}]
from gaiaxpy import PhotometricSystem, generate
print(PhotometricSystem.get_available_systems()["dr4"])

input_file = "XP_CONTINUOUS_DR4.ecsv"
raw = generate(
    input_file,
    PhotometricSystem.DR4_SDSS,
    save_file=False
)

standardised = generate(
    input_file,
    PhotometricSystem.DR4_SDSS_Std,
    save_file=False
)
\end{lstlisting}

For traceability, the metadata associated with a photometric-system
configuration can be accessed directly from the corresponding
\texttt{PhotometricSystem} member. For example:

\begin{lstlisting}
from gaiaxpy import PhotometricSystem

system = PhotometricSystem.DR4_Gaia_Vega
filter_metadata = system.get_metadata()
\end{lstlisting}

This metadata includes the configuration version and, where provided, its description, change history, internal identifiers, and bibliographic reference.

GaiaXPy also includes some photometric systems with value-added inverse basis functions. These are identified by the suffix \texttt{VA}. For example, using \texttt{PhotometricSystem.DR4\_SDSS\_VA} will compute synthetic photometry in the SDSS photometric system using the corresponding value-added inverse basis functions.

Similar examples are available in Appendix D of \cite{DR4-DPACP-286}.

\subsection{Simulating \gaia XP spectra}
\label{sec:workflow-simulate}

The \texttt{simulate} function generates \gaia XP continuous-spectrum representations from externally supplied spectral energy distributions. The input may be provided as a file or as a \texttt{pandas.DataFrame} containing a unique source identifier together with the sampled flux values in \(\mathrm{W\,nm^{-1}\,m^{-2}}\). The corresponding wavelength sampling, expressed in nanometres, is supplied through the \texttt{sampling} argument.

\begin{lstlisting}[
    caption={Simulation of \gaia XP spectra from external spectral energy distributions.},
    label={lst:simulate}
]
import numpy as np
from gaiaxpy import simulate

sampling = np.linspace(330, 1020, num=891)

simulated_spectra, sampling = simulate(
    "spectra.csv",
    sampling=sampling,
    save_file=False
)
\end{lstlisting}

The returned table contains the simulated BP and RP coefficients, their uncertainties, and their packed correlations. Each flux array in \texttt{spectra.csv} must be sampled at the wavelengths supplied to \texttt{simulate}. The function also returns that input wavelength grid.

\subsection{Evaluating models for epoch spectra}
\label{sec:workflow-epoch}

This example uses the two interfaces described in Section~\ref{sec:epoch-functionality} to model the BP and RP epoch spectra of one source, assuming usable observations are available for both photometers. We obtain the matrices for both photometers in a single call to each function, then fit a source model to the transits of each photometer and illustrate how the predictions obtained through the two interfaces are related.

The instrument calibration is first loaded from the calibration library, which is an HDF5 file distributed separately from GaiaXPy. Information on obtaining the calibration library is provided in \hyperref[sec:availability]{Data Availability}.

\begin{lstlisting}[language=Python]
from gaiaxpy import (
    evaluate_aij, evaluate_design, load_calibration_libraries, load_epoch_spectra
)

source_id = 123456789
epoch_file = "XP_EPOCH_SPECTRA.ecsv.gz"
calibrations = load_calibration_libraries(
    "xp_epoch_calibration_dr4.h5"
)

epochs = load_epoch_spectra(
    epoch_file,
    source_ids=[source_id]
)

aij_table = evaluate_aij(
    epochs,
    calibrations
)

design_matrices_table = evaluate_design(
    aij_table
)
\end{lstlisting}

To use the fitted coefficients directly with these design matrices, we use the same basis as \texttt{evaluate\_design} for each photometer. The bundled DR4 basis configuration is a NumPy \texttt{.npz} archive containing the BP and RP knots\footnote{In \url{https://github.com/gaia-dpci/GaiaXPy/blob/3.0.0/src/gaiaxpy/config/fluxCal_DIOPS-1620_BS_opt_800K_NoErrorCorrection.npz} the knot vectors are stored under the keys \path{basisDefinition/spline/bpConfig/knots} and \path{basisDefinition/spline/rpConfig/knots}, respectively.} as one-dimensional NumPy arrays, together with their spline orders and transformation matrices. For each photometer, we construct the cubic B-splines from the configured knots and order, then apply the supplied transformation to reproduce the XP basis functions used by \texttt{evaluate\_design}. We fit a single coefficient vector to all retained transits of each photometer.

\begin{lstlisting}[language=Python]
import numpy as np
from gaiaxpy.config.paths import bspline_bases_file
from gaiaxpy.xp_epoch_spectra import (
    BSplineBasis, LinearSourceModel, ScaledBasis, SourceUpdate, XpType
)

class PublishedXPBasis(BSplineBasis):
    def __init__(self, knots, order, transform):
        super().__init__(knots, degree=order - 1)
        self.transform = transform

    def evaluate(self, pwl):
        return self.transform @ super().evaluate(pwl)

models, fits = {}, {}

with np.load(bspline_bases_file) as config:
    for xp in (XpType.BP, XpType.RP):
        band = xp.name.lower()
        key = f"basisDefinition/spline/{band}Config"
        knots = config[f"{key}/knots"]
        order = int(config[f"{key}/order"])
        n_basis = len(knots) - order
        transform = config[f"{key}/transformationMatrix"].reshape(
            n_basis, n_basis
        )

        basis = PublishedXPBasis(knots, order, transform)
        model = LinearSourceModel(ScaledBasis(basis))
        band_epochs = [
            epoch for epoch in epochs[source_id] if epoch.xp == xp
        ]
        fits[band] = SourceUpdate(
            band_epochs, model, calibrations
        ).solve()
        models[band] = model
\end{lstlisting}

For illustration, we compute the predicted fluxes for the first BP transit retained in the fit using both interfaces.

\begin{lstlisting}[language=Python]
model, fit = models["bp"], fits["bp"]
transit_id = fit.epochs[0].transit_id
row = design_matrices_table.loc[
    (design_matrices_table["source_id"] == source_id)
    & (design_matrices_table["transit_id"] == transit_id)
].iloc[0]

keep = fit.epoch_index == 0
samples = fit.sample_index[keep]
matrix_flux = row["bp_a_ij"] @ row["bp_design"] @ model.coefficients
fitted_flux = model.apply(fit)[keep]
\end{lstlisting}

For the samples retained in this transit, \texttt{fitted\_flux} is equivalent to \texttt{matrix\_flux[samples]}. The same holds for RP.

\subsection{Exporting output data}

For \texttt{convert}, \texttt{calibrate}, \texttt{generate}, and \texttt{simulate}, writing the output is controlled through the \texttt{save\_file} argument, which is \texttt{True} by default. When the input is provided as a file, the output is by default written in the same format as the input file. For inputs supplied as \texttt{pandas.DataFrame} objects, \gaia source identifiers, or \gaia Archive queries, the default output format is CSV. This behaviour can be overridden using the \texttt{output\_format} argument.

The following example exports a sampled spectrum table as XML (VOTable):

\begin{lstlisting}
from gaiaxpy import convert

input_file = "XP_CONTINUOUS.ecsv"
converted_data, _ = convert(
    input_file,
    save_file=True,
    output_file="my_gaiaxpy_output",
    output_format="xml"
)
\end{lstlisting}

The metadata associated with a result returned in memory can be accessed
through the attributes of the output \texttt{DataFrame}:

\begin{lstlisting}
converted_data, _ = convert(
    input_file,
    save_file=False
)

metadata = converted_data.attrs[
    "gaiaxpy_metadata"
]
\end{lstlisting}

Metadata can also be read directly from a saved result without loading the output table:

\begin{lstlisting}
from gaiaxpy.output import read_output_metadata

metadata = read_output_metadata(
    "my_gaiaxpy_output.xml"
)
\end{lstlisting}

\section{Conclusions}

GaiaXPy provides a common interface for evaluating continuous spectra in the internal pseudo-wavelength system, reconstructing externally calibrated spectra, generating synthetic photometry, simulating DR4 XP continuous spectra, and visualising sampled spectra. The package supports both DR3 and DR4 mean spectra while accounting for the differences between their basis functions, calibration products and available functionality.

GaiaXPy also provides tools for working with the partially-calibrated XP epoch spectra released in DR4. These tools identify and evaluate the instrument model applicable to each observation, construct the matrices required to propagate a model spectrum into the corresponding epoch, and support fitting source models to the observed samples.

A shared input layer allows the principal operations to accept \gaia Archive files, \texttt{pandas.DataFrame} objects, source identifiers, and ADQL queries where applicable. Supported local inputs include the principal tabular and astronomical formats distributed through the \gaia Archive, as well as gzip-compressed files and ZIP archives. Release-dependent configuration resources allow the same public interfaces to select the appropriate bases, calibration models, photometric systems and corrections.

The package is tested using stored reference products, format-equivalence tests, and continuous integration across the supported environments. By providing maintained implementations of the transformations required to use \gaia XP data, GaiaXPy supports reproducible analysis of the large spectrophotometric datasets available in \gdr3 and DR4.

\section*{Acknowledgements}

This work uses data from ESA's \textit{Gaia} mission (\url{https://www.cosmos.esa.int/gaia}). The data were processed by the \textit{Gaia} Data Processing and Analysis Consortium (DPAC, \url{https://www.cosmos.esa.int/web/gaia/dpac/consortium}), with funding from national institutions, particularly those participating in the \textit{Gaia} Multilateral Agreement. GaiaXPy was developed within DPAC Coordination Unit 5 (CU5) and the Data Processing Centre at the Institute of Astronomy, Cambridge (DPCI).

This work has been financially supported by the United Kingdom Space Agency, through the following grants to the University of Cambridge, ST/W002469/1, ST/X00158X/1, ST/Z000467/1, ST/Z000475/1, ST/Z000459/1.

This work was financed within the Tenure Track Pilot Programme of the Croatian Science Foundation and the Ecole Polytechnique Fédérale de Lausanne and the Project TTP-2018-07-1171 Mining the variable sky, with the funds of the Croatian-Swiss Research Programme and is supported by the Croatian Science Foundation under the project number IP-2025-02-1942.

\section*{Data Availability}
\label{sec:availability}

The GaiaXPy source code and test data are available from the project repository at \href{https://github.com/gaia-dpci/GaiaXPy/tree/3.0.0}{GaiaXPy 3.0.0 release tag} and are archived on Zenodo (\href{https://doi.org/10.5281/zenodo.24749625}{doi:10.5281/zenodo.24749625}). GaiaXPy is distributed under the BSD 3-Clause licence (\url{https://github.com/gaia-dpci/GaiaXPy/blob/3.0.0/LICENCE}). Documentation and tutorials are available from the official GaiaXPy website at \url{https://gaia-dpci.github.io/GaiaXPy-website}.

The GaiaXPy package is available via \href{https://pypi.org/}{PyPI} and \href{https://anaconda.org/anaconda/conda}{Conda}.

The \gaia data products described in this paper are available through the \gaia Archive at \url{https://gea.esac.esa.int/archive}.

The calibration file required to work with XP epoch spectra can be obtained at \url{http://anonftp.cosmos.esa.int/pub/GAIA_PUBLIC_DATA/Gaia_DR4/gaia-dr4-gaiaxpy.zip}. Instructions on how to access this file are also available in the package documentation and tutorials.

\section*{Software support}

Bugs and other issues should be reported via the GaiaXPy GitHub issue tracker at \url{https://github.com/gaia-dpci/GaiaXPy/issues}. The issue tracker may also be used to request new photometric filters to be made available for external loading with \texttt{load\_additional\_systems}.



\bibliographystyle{rasti}
\nocite{pandas}
\bibliography{dpac,dr4-papers,custom}




\appendix

\section{Bundled photometric systems}

The following identifiers can be selected from \texttt{PhotometricSystem} in GaiaXPy~3.0.0. Where present, the \texttt{\_Std} suffix denotes a standardised system, and \texttt{\_VA} denotes a value-added inverse basis configuration. Further identifiers may become available after loading additional filter configurations (see Section~\ref{sec:generate}).

\subsection*{DR3}
\begin{lstlisting}[numbers=none,frame=none,language={}]
DR3_DECam, DR3_Els_Custom_W09_S2,
DR3_Euclid_VIS, DR3_Gaia_2,
DR3_Gaia_Vega, DR3_H_Custom,
DR3_Halpha_Custom_AB, DR3_Hipparcos_Tycho,
DR3_HST_ACSWFC, DR3_HST_HUGS_Std,
DR3_HST_WFC3UVIS, DR3_HST_WFPC2,
DR3_IPHAS, DR3_JKC,
DR3_JKC_Std, DR3_JPAS,
DR3_JPLUS, DR3_JWST_NIRCAM,
DR3_LSST, DR3_PanSTARRS1,
DR3_PanSTARRS1_Std, DR3_Pristine,
DR3_SDSS, DR3_SDSS_Std,
DR3_Sky_Mapper, DR3_Stromgren,
DR3_Stromgren_Std, DR3_WFIRST
\end{lstlisting}
\subsection*{DR4}
\begin{lstlisting}[numbers=none,frame=none,language={}]
DR4_DES, DR4_DES_Std,
DR4_Els_Custom_W09_S2, DR4_Euclid_VIS,
DR4_Gaia_2, DR4_Gaia_AB,
DR4_Gaia_GAIA, DR4_Gaia_Vega,
DR4_H_Custom, DR4_Halpha_Custom,
DR4_Halpha_Custom_AB, DR4_Hipparcos_Tycho,
DR4_HST_ACSWFC, DR4_HST_HUGS,
DR4_HST_HUGS_Std, DR4_HST_WFC3UVIS,
DR4_HST_WFPC2, DR4_IPHAS,
DR4_IPHAS_Custom_W09_S2, DR4_JKC,
DR4_JKC_Std, DR4_JPAS,
DR4_JPLUS, DR4_JWST_NIRCAM,
DR4_LSST, DR4_PanSTARRS1,
DR4_PanSTARRS1_Std, DR4_Pristine_Ca_HK,
DR4_Pristine_Ca_HK_Std, DR4_Pristine_Ca_HK_VA,
DR4_Pristine_Ca_HK_VA_Std, DR4_RGB,
DR4_SC56, DR4_SDSS,
DR4_SDSS_Std, DR4_SDSS_VA,
DR4_Sky_Mapper, DR4_Stromgren,
DR4_Stromgren_AB, DR4_Stromgren_Std,
DR4_Stromgren_VA, DR4_U_Custom,
DR4_WFIRST
\end{lstlisting}

\section{Performance results}
\label{app:performance}

The benchmarks cover the operations described in Section~\ref{sec:performance}. The reported values are median wall-clock execution times in seconds.

\subsection{XP mean spectra}

\begin{figure*}
    \centering
    \includegraphics[width=0.9\textwidth]{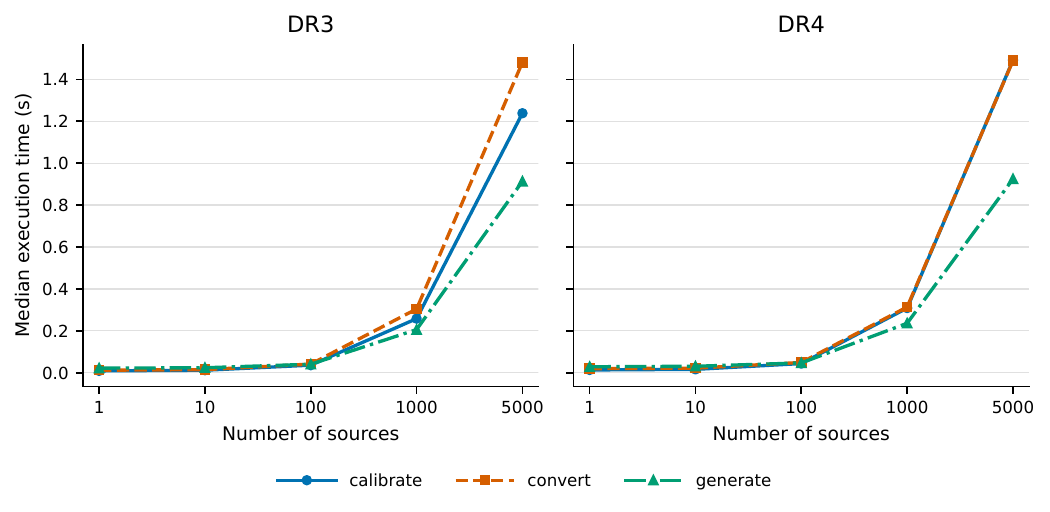}
    \caption{Median execution time of \texttt{calibrate}, \texttt{convert}, and \texttt{generate} as a function of the number of input sources for \gdr3 and DR4. Input spectra were supplied as pandas DataFrames, and the results were returned in memory.}
    \label{fig:source-scaling}
\end{figure*}

Figure~\ref{fig:source-scaling} shows the execution times of \texttt{calibrate}, \texttt{convert}, and \texttt{generate} as a function of the number of sources for DR3 and DR4. For \texttt{convert} and \texttt{calibrate} the default sampling was used. These measurements use in-memory inputs and outputs.

\begin{figure*}
    \centering
    \includegraphics[width=\textwidth]{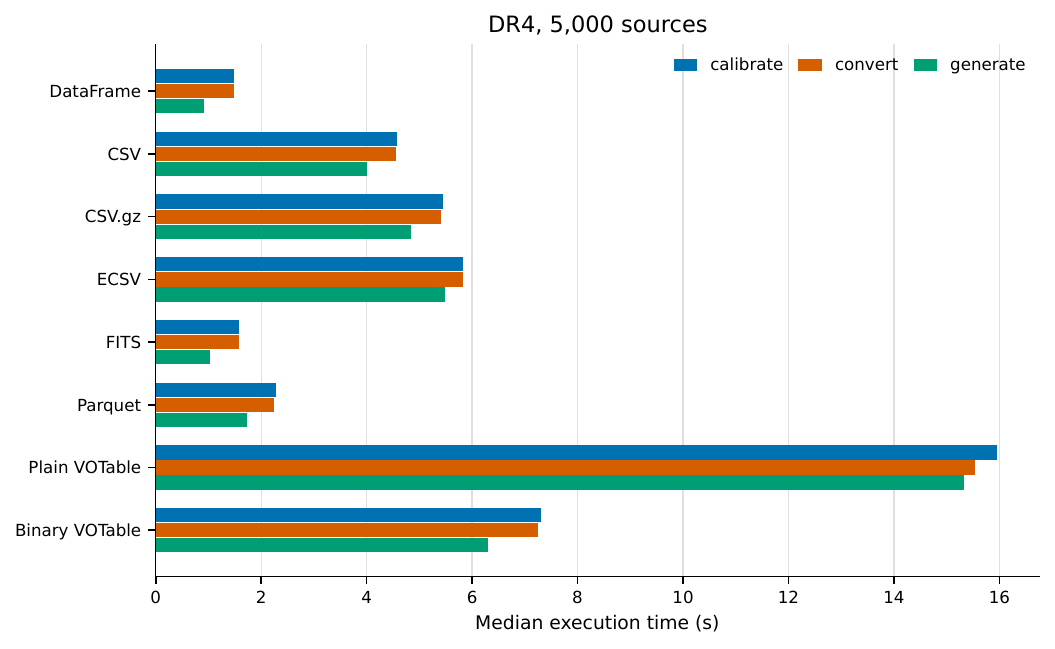}
    \caption{Median execution time of \texttt{calibrate}, \texttt{convert}, and \texttt{generate} for 5,000 \gdr4 sources supplied in different input formats. Results were returned in memory.}
    \label{fig:input-formats}
\end{figure*}

\begin{figure*}
    \centering
    \includegraphics[width=\textwidth]{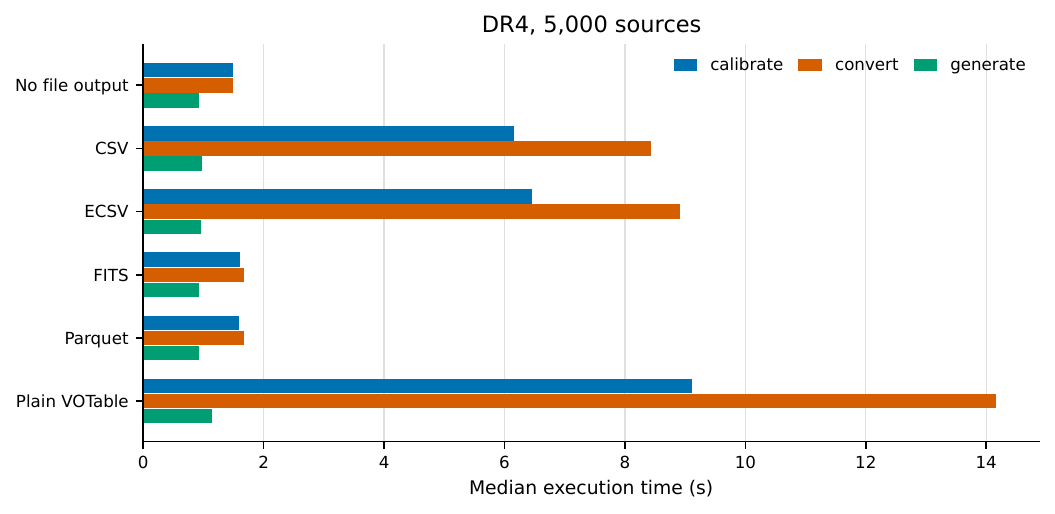}
    \caption{Median execution times of the mean-spectrum operations for 5,000 DR4 sources supplied as pandas DataFrames. The in-memory baseline is compared with runs that write the results in different file formats.}
    \label{fig:output-formats}
\end{figure*}

Figures~\ref{fig:input-formats} and \ref{fig:output-formats} present the execution times obtained using different input and output formats, respectively, for 5,000 DR4 sources. In the input-format benchmarks, spectra were read from files and the results were returned in memory, without writing to disk. Conversely, in the output-format benchmarks, input spectra were supplied as \texttt{pandas.DataFrame} and the results were written to files. In both cases, the measured execution times include the scientific computations and the corresponding file I/O operations.

\begin{figure*}
    \centering
    \includegraphics[width=\textwidth]{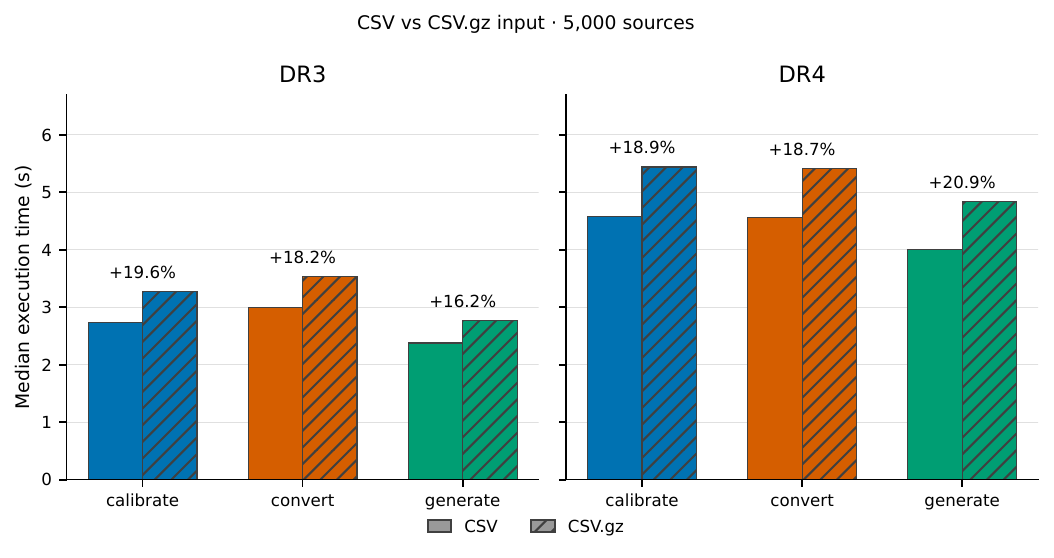}
    \caption{Median execution times for uncompressed and gzip-compressed CSV inputs containing 5,000 sources, shown for DR3 and DR4. Percentages give the increase relative to uncompressed CSV for each operation. Results were returned in memory.}
    \label{fig:mean-csv-gzip}
\end{figure*}

Figure~\ref{fig:mean-csv-gzip} compares uncompressed and gzip-compressed CSV input for 5,000 sources in each release. Gzip-compressed input increased the median execution time by 16--21\% across the operations and releases tested.

\subsection{XP epoch spectra}

\begin{figure*}
    \centering
    \includegraphics[width=\textwidth]{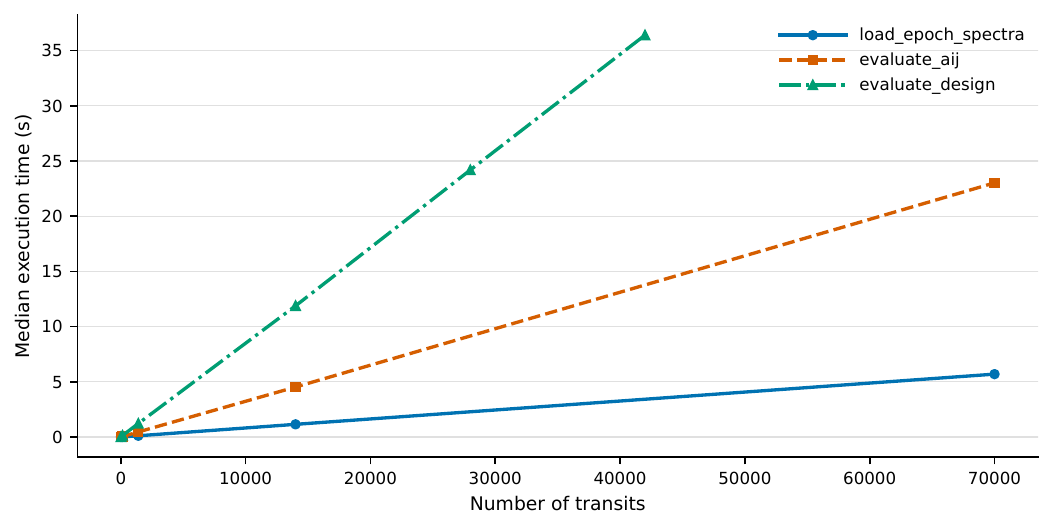}
    \caption{Median execution time of each DR4 epoch-spectrum operation as a function of the number of transits. The plotted points show the workloads measured for each operation.}
    \label{fig:epoch-performance}
\end{figure*}

Figure~\ref{fig:epoch-performance} shows the execution times for \texttt{load\_epoch\_spectra}, \texttt{evaluate\_aij}, and \texttt{evaluate\_design}. At 70,000 transits, loading the spectra took approximately 5.7~s and evaluating the instrument-response matrices took approximately 23~s. The largest workload measured for \texttt{evaluate\_design} was 42,000 transits, with a median execution time of approximately 36~s.

\subsection{Simulated XP mean spectra}

\begin{figure*}[t]
    \centering
    \begin{minipage}[t]{0.48\textwidth}
    \vspace{0pt}
        \centering
        \includegraphics[width=\linewidth]{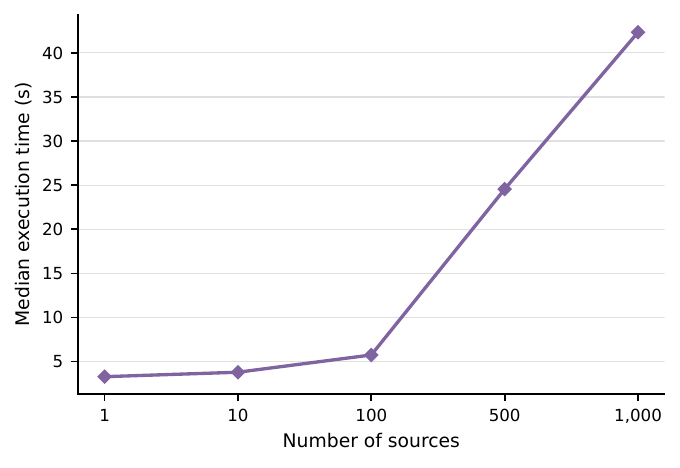}
        \caption{Median execution time of \texttt{simulate} as a function of the number of input spectra. Input spectra were supplied as pandas DataFrames, and results were returned in memory.}
        \label{fig:simulate-scaling}
    \end{minipage}
    \hfill
    \begin{minipage}[t]{0.48\textwidth}
    \vspace{0pt}
        \centering
        \includegraphics[width=\linewidth]{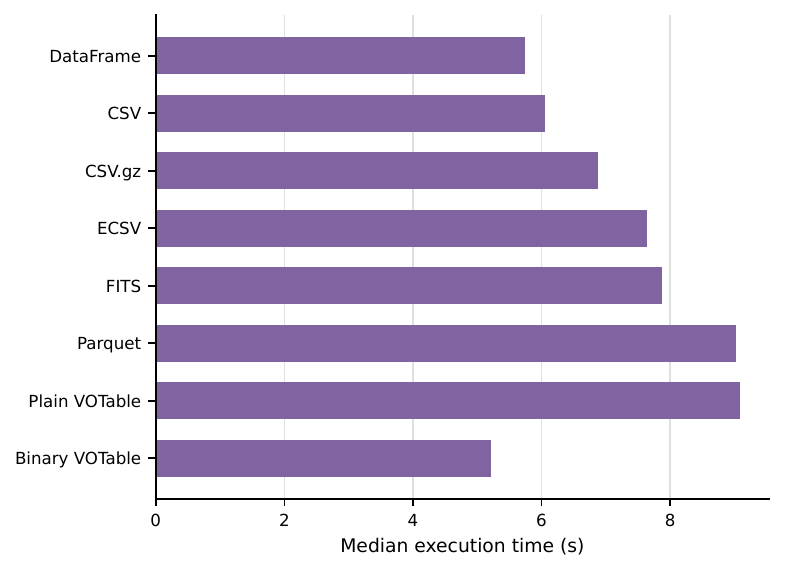}
        \caption{Median execution time of \texttt{simulate} for 100 SEDs supplied in different formats. Results were returned in memory without writing to disk.}
        \label{fig:simulate-input-formats}
    \end{minipage}
\end{figure*}

The performance of \texttt{simulate} was evaluated separately. Figure~\ref{fig:simulate-scaling} shows the execution time as a function of the number of input spectra, supplied as pandas DataFrames. The median execution time increases from approximately 3.29~s for a single spectrum to 5.75~s for 100 spectra, 24.43~s for 500 spectra, and 42.33~s for 1,000 spectra.

The relatively small differences in execution time between the smallest workloads suggest a substantial fixed overhead, potentially associated with loading and initialising the model ensemble. At larger input sizes, the execution time increases approximately linearly with the number of spectra.

\begin{figure*}
    \centering
\begin{minipage}[t]{0.48\textwidth}
\vspace{0pt}
\centering
    \includegraphics[width=\linewidth]{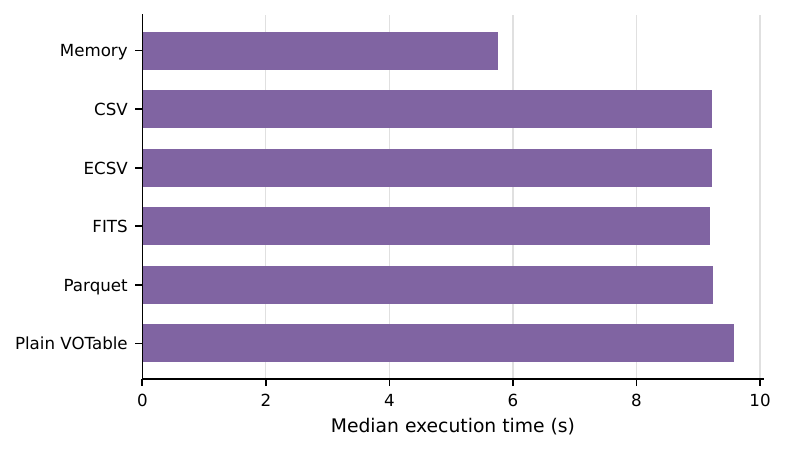}
    \caption{Median execution time of \texttt{simulate} for 100 SEDs using different output formats. Input spectra were supplied as pandas DataFrames.}
    \label{fig:simulate-output-formats}
\end{minipage}
\hfill
\begin{minipage}[t]{0.48\textwidth}
\vspace{0pt}
\centering
    \includegraphics[width=\linewidth]{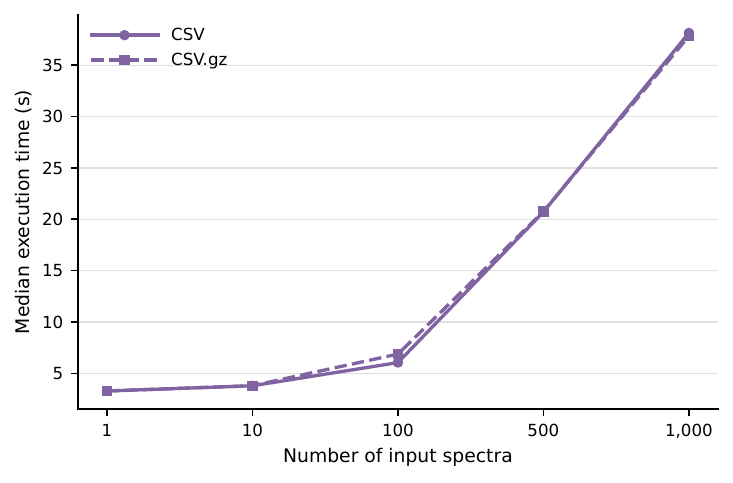}
    \caption{Median execution time of \texttt{simulate} using CSV and gzip-compressed CSV input files for different numbers of input SEDs. Results were returned in memory.}
    \label{fig:simulate-compression}
\end{minipage}
\end{figure*}

Figures~\ref{fig:simulate-input-formats} and \ref{fig:simulate-output-formats} show the execution times obtained with different input and output formats for a fixed workload of 100 SEDs. Figure \ref{fig:simulate-compression} compares uncompressed and gzip-compressed CSV input across workload sizes.

\subsection{Additional processing configurations}

The remaining benchmarks examine the performance of ZIP inputs and the optional error-correction procedure used in the generation of synthetic photometry.

\begin{figure*}
    \centering
    \includegraphics[width=\textwidth]{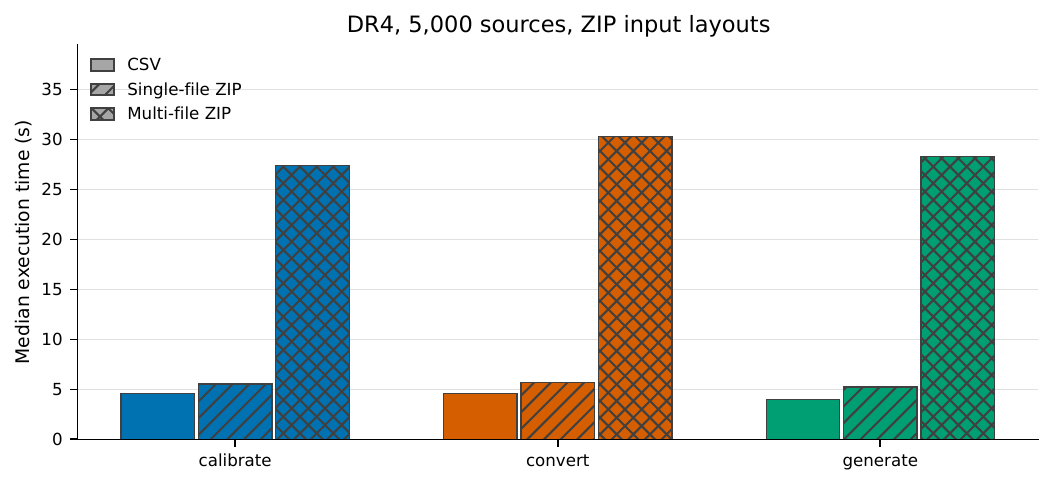}
    \caption{Median execution times of \texttt{calibrate}, \texttt{convert}, and \texttt{generate} for 5,000 \gdr4 sources supplied as an uncompressed CSV file, a ZIP archive containing a single CSV file (single-file ZIP), or a ZIP archive containing one CSV file per source (multi-file ZIP). Results were returned in memory.}
    \label{fig:zip-layouts}
\end{figure*}

Figure~\ref{fig:zip-layouts} compares three input configurations for the mean-spectrum operations: an uncompressed CSV file, a ZIP archive containing a single CSV file with all sources, and a ZIP archive containing one CSV file per source. The two ZIP configurations correspond to the data structures available when retrieving spectra from the \gaia Archive through DataLink, namely \texttt{DATAMODEL\_GAIA} (formerly \texttt{RAW}), which groups all sources into a single table, and \texttt{DATAMODEL\_STANDARD} (formerly \texttt{INDIVIDUAL}), which provides a separate table for each source.

For 5,000 \gdr4 sources, the median execution times using uncompressed CSV input range from approximately 4.0 to 4.6~s across the three operations. When the input is supplied as a ZIP file containing a single CSV file, execution times increase to approximately 5.2 to 5.7~s. By contrast, when the input ZIP file contains one CSV file per source, a substantially larger increase, with execution times ranging from approximately 27 to 30~s is observed.

The considerably longer execution times observed for the multi-file configuration are likely associated with the overhead of extracting and parsing individual files, creating separate DataFrames, and subsequently concatenating them into a single DataFrame.

\begin{figure*}
    \centering
    \includegraphics[width=0.9\textwidth]
        {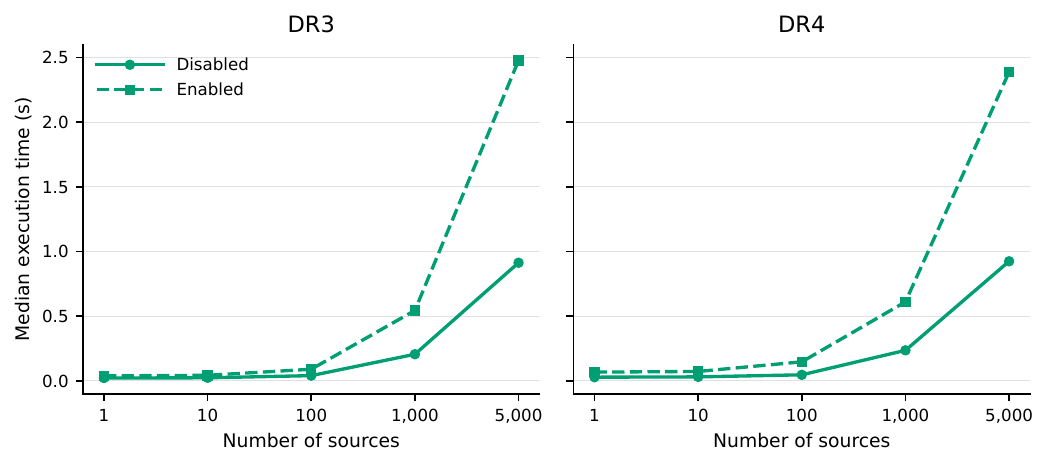}
    \caption{Median execution time of \texttt{generate} as a
    function of the number of sources for \gdr3 and DR4, with
    error correction enabled and disabled. Input spectra were
    supplied as pandas DataFrames, and results were returned
    in memory.}
    \label{fig:error-correction-performance}
\end{figure*}

Figure~\ref{fig:error-correction-performance} compares the execution times of \texttt{generate} with the optional error-correction procedure enabled and disabled for both releases. These measurements provide an indication of the performance of the two processing configurations over different input sizes.

\begin{figure*}
    \centering
    \includegraphics[width=0.65\textwidth]
        {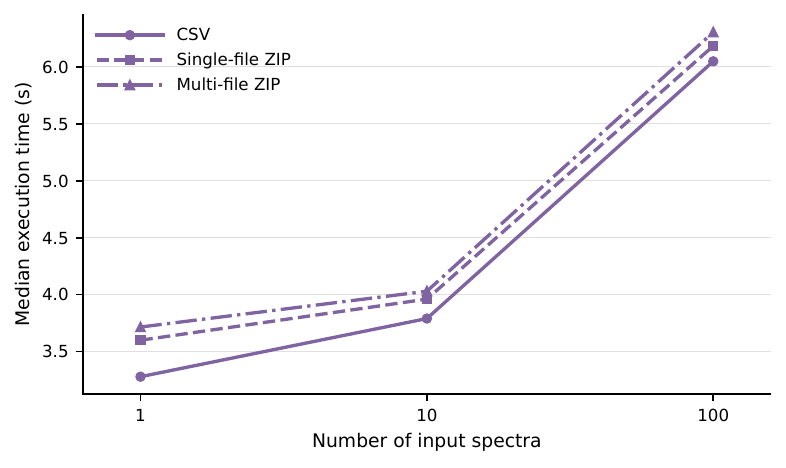}
    \caption{Median execution time of \texttt{simulate} using
    an uncompressed CSV file, a single-file ZIP archive, and
    a multi-file ZIP archive for different numbers of input
    SEDs. Results were returned in memory.}
    \label{fig:simulate-zip}
\end{figure*}

Finally, Figure~\ref{fig:simulate-zip} compares the execution times of \texttt{simulate} using an uncompressed CSV file and the two ZIP input layouts for workloads of up to 100 spectra. The differences between the three configurations are relatively small at these input sizes. The execution time includes both input parsing and the actual simulation processing.

\bsp	
\label{lastpage}
\end{document}